\documentclass[longauth]{aa}

\usepackage{graphicx}
\usepackage{txfonts}
\usepackage{caption}
\usepackage{multirow}
\usepackage{threeparttablex}
\usepackage{xcolor}
\usepackage{rotating}
\usepackage{listings}
\usepackage{romannum}
\usepackage{lipsum}
\usepackage{subcaption}         
\usepackage{lscape}             
\usepackage{placeins}           

\usepackage{hyperref}
\makeatletter
\DeclareRobustCommand*{\fieldName}[1]{%
      \begingroup\@fieldName\scantokens{\texttt{\small
      {#1}}\noexpand}\endgroup}
\begingroup\lccode`\~=`\_\relax
\lowercase{\endgroup\def\@fieldName{\catcode`\_=\active \let~\_}}
\makeatother

\providecommand{\linktodoc}{https://geapre.esac.esa.int/archive/documentation/GDR3}

\newcommand{\Gaia}{\textit{Gaia}}
\newcommand{\VR}{V_{\mathrm{R}}}

\makeatother

\begin{document}

   \title{\Gaia~Data Release 4: Deblending the RVS spectra}

   \subtitle{}

   \author{
G. M. ~Seabroke\inst{\ref{inst:01}}\corrauth{g.seabroke@ucl.ac.uk}
\and P.~Sartoretti\inst{\ref{inst:unidia},\ref{inst:lira}}\email{paola.sartoretti@obspm.fr}
 \and C.        ~Allende Prieto          \inst{\ref{inst:01},\ref{inst:tenerife1},\ref{inst:tenerife2}}\email{carlos.allende.prieto@iac.es}
\and M.~Cropper\inst{\ref{inst:01}}\email{m.cropper@ucl.ac.uk}
 \and K.~Benson\inst{\ref{inst:01}}\email{k.benson@ucl.ac.uk}
 \and H.E.~Huckle\inst{\ref{inst:01}}\email{h.huckle@ucl.ac.uk}
   \and M.~Smith\inst{\ref{inst:01}}\email{ucasmsm@ucl.ac.uk}
  \and C.~Dolding\inst{\ref{inst:01}}\email{c.dolding@ucl.ac.uk}
   \and S.~Baker\inst{\ref{inst:01}}\email{steven.baker@ucl.ac.uk}
  \and Y.~Fr\'{e}mat\inst{\ref{inst:06}}\email{yves.fremat@observatory.be}
   \and E.~Gosset\inst{\ref{inst:10},\ref{inst:14}}\email{Eric.Gosset@uliege.be}
   \and A.~Guerrier\inst{\ref{inst:07}}\email{Antoine.Guerrier@cnes.fr}
      \and P.~Panuzzo\inst{\ref{inst:unidia},\ref{inst:lira}}\email{pasquale.panuzzo@obspm.fr}
      \and D.~Katz\inst{\ref{inst:lira}}\email{David.Katz@obspm.fr}
      \and F.~Th\'{e}venin\inst{\ref{inst:08}}\email{frederic.thevenin@oca.eu}
     \and R.~Blomme\inst{\ref{inst:06}}\email{ronny.blomme@oma.be}
      \and Y.~Damerdji\inst{\ref{inst:09},\ref{inst:crma},\ref{inst:10}}\email{yassine.damerdji@craag.edu.dz}
      \and R.~Haigron\inst{\ref{inst:unidia},\ref{inst:lira}}\email{regis.haigron@obspm.fr}
      \and O.~Marchal\inst{\ref{inst:11}}\email{olivier.marchal@astro.unistra.fr}
      \and L.~Chemin\inst{\ref{inst:11}}\email{laurent.chemin@astro.unistra.fr}
      \and M.~David\inst{\ref{inst:13}}\email{marc.david@uantwerpen.be}
      \and K.~Weingrill\inst{\ref{inst:potsdam}}\email{kweingrill@aip.de}
      \and A.~Lobel\inst{\ref{inst:06}}\email{alex.lobel@oma.be}
      \and G.~Plum\inst{\ref{inst:02}}\email{guillaume.plum@obspm.fr}
      \and N.~Samaras\inst{\ref{inst:06},\ref{inst:prague}}\email{nsamaras@uottawa.ca}
      \and O.~Snaith\inst{\ref{inst:02},\ref{inst:newcastle}}\email{owain.snaith@newcastle.ac.uk}
      \and C.~Soubiran\inst{\ref{inst:15}}\email{caroline.soubiran@u-bordeaux.fr}
      \and O.~Vanel\inst{\ref{inst:unidia},\ref{inst:lira}}\email{olivier.vanel@obspm.fr}
      \and T.~Zwitter\inst{\ref{inst:16}}\email{tomaz.zwitter@fmf.uni-lj.si}
      \and N.~Brouillet\inst{\ref{inst:15}}\email{nathalie.brouillet@u-bordeaux.fr}
      \and E.~Caffau\inst{\ref{inst:lira}}\email{Elisabetta.Caffau@obspm.fr}
      \and F.~Crifo\inst{\ref{inst:02}} \email{fcrifo@free.fr}
      \and C.~Fabre\inst{\ref{inst:17},\ref{inst:07}}\email{Claire.Fabre@cnes.fr}
      \and F.~Fragkoudi\inst{\ref{inst:02},\ref{inst:durham}}\email{francesca.fragkoudi@durham.ac.uk}
      \and A.~Jean-Antoine Piccolo\inst{\ref{inst:07}}\email{Anne.Jean-Antoine-Piccolo@cnes.fr}
      \and C.~Panem\inst{\ref{inst:07}}\email{chpanem@gmail.com}
      \and Y.~Lasne\inst{\ref{inst:07}}\email{yannick.lasne@thalesgroup.com}
      \and N.~Leclerc\inst{\ref{inst:unidia},\ref{inst:lira}}\email{nicolas.leclerc@obspm.fr}
      \and A.~Mastrobuono-Battisti\inst{\ref{inst:02},\ref{inst:18}}\email{alessandra.mastrobuono@unipd.it}
      \and F.~Royer\inst{\ref{inst:lira}}\email{frederic.royer@obspm.fr}
      \and Y.~Viala\inst{\ref{inst:02}}\email{yves.viala0875@orange.fr}
      \and J.~Zorec\inst{\ref{inst:19}}\email{zorec@iap.fr}
      \and M.~Taylor\inst{\ref{inst:23}}\email{m.b.taylor@bristol.ac.uk}
   }  

\institute{
Mullard Space Science Laboratory, University College London, Holmbury St Mary, Dorking, Surrey, RH5 6NT, United Kingdom
\label{inst:01}
   	\and UNIDIA, Observatoire de Paris, Universit\'{e} PSL, CNRS, 5 place Jules Janssen, 92190 Meudon, France
   	\label{inst:unidia}
   	\and LIRA, Observatoire de Paris, Universit\'{e} PSL, Sorbonne Universit\'{e}, Universit\'{e} Paris Cit\'{e}, CY Cergy Paris Universit\'{e}, CNRS, 5 Place Jules Janssen, 92190 Meudon, France
   	\label{inst:lira}
	 \and Instituto de Astrof\'{\i}sica de Canarias, E-38205 La Laguna, Tenerife, Spain\relax                                                                
	 \label{inst:tenerife1}
\and Universidad de La Laguna, Departamento de Astrof\'{\i}sica, E-38206 La Laguna, Tenerife, Spain\relax    
\label{inst:tenerife2} 
   	\and
   	Royal Observatory of Belgium, Ringlaan 3, B-1180 Brussel, Belgium
   	\label{inst:06}
	\and Institut d'Astrophysique et de G\'{e}ophysique, Universit\'{e} de Li\`{e}ge, 19c, All\'{e}e du 6 Ao\^{u}t, B-4000 Li\`{e}ge, Belgium
   	\label{inst:10}
	\and F.R.S.-FNRS, Rue d'Egmont 5, B-1000 Brussels, Belgium                                                                                                                                           
   	\label{inst:14}
	\and CNES Centre Spatial de Toulouse, 18 avenue Edouard Belin, F-31401 Toulouse Cedex 9, France                                                                                                        
   	\label{inst:07}
	\and Universit\'{e} C\^{o}te d’Azur, Observatoire de la C\^{o}te d’Azur, CNRS, Laboratoire Lagrange, Boulevard de l’Observatoire, CS 34229, 06304 Nice, France
   	\label{inst:08}
	\and CRAAG - Centre de Recherche en Astronomie, Astrophysique et G\'{e}ophysique, Route de l'Observatoire, Bp 63 Bouzareah, DZ-16340, Alger, Alg\'{e}rie                                            
   	\label{inst:09}
   	\and Research Center in Applied Mathematics (CRMA), Sidi Abdellah Scientific and Technological Hub, Algeria
   	\label{inst:crma}
	\and Observatoire Astronomique de Strasbourg, Universit\'{e} de Strasbourg, CNRS, UMR 7550, 11 rue de l'Universit\'{e}, 67000 Strasbourg, France
   	\label{inst:11}
	\and Universiteit Antwerpen, Onderzoeksgroep Toegepaste Wiskunde, Middelheimlaan 1, B-2020 Antwerpen, Belgium                                                                                         
   	\label{inst:13}
	\and  GEPI, Observatoire de Paris, Universit\'{e} PSL, CNRS, 5 Place Jules Janssen, F-92190 Meudon, France
   	\label{inst:02}
   	\and Leibniz Institute for Astrophysics Potsdam (AIP), An der Sternwarte 16, D-14482 Potsdam, Germany
   	\label{inst:potsdam}
   	\and Department of Physics, University of Ottawa, Ottawa, Canada K1N 6N5
   	\label{inst:prague}
	\and School of Mathematics, Statistics and Physics, Newcastle University, Newcastle upon Tyne, NE1 7RU, UK\relax
\label{inst:newcastle}
   	\and Laboratoire d'astrophysique de Bordeaux, Universit\'{e} de Bordeaux, CNRS, B18N, all{\'e}e Geoffroy Saint-Hilaire, F-33615 Pessac, France\label{inst:15}
   	\and Faculty of Mathematics and Physics, University of Ljubljana, Jadranska ulica 19, SLO-1000 Ljubljana, Slovenia                                                                               
   	\label{inst:16}
   	\and ATOS for CNES Centre Spatial de Toulouse, 18 avenue Edouard Belin, 31401 Toulouse Cedex 9, France
   	\label{inst:17}
	\and Institute for Computational Cosmology, Department of Physics, Durham University, South Road, Durham, DH1 3LE, United Kingdom\relax    
\label{inst:durham} 
   	\and Dipartimento di Fisica e Astronomia ``Galileo Galilei", Univ. di Padova, Vicolo dell’Osservatorio 3, Padova, IT-35122
   	\label{inst:18}
   	\and Sorbonne Université CNRS, UMR 7095, Institut d’Astrophysique
   	de Paris, 75014 Paris, France\label{inst:19}
\and H. H. Wills Physics Laboratory, Tyndall Avenue, University of Bristol, United Kingdom\relax    
\label{inst:23} 
}

\date{Received ; accepted }

  \abstract
 {The Radial Velocity Spectrometer (RVS) onboard \Gaia\ is a slitless
 spectrograph, so the spectra of neighbouring sources overlap on the focal
 plane. Overlapping spectra were excluded from the processing for \Gaia\ DR2,
 which limited the sky completeness of the radial velocity catalogue and allowed
 some spurious radial velocities into it.}
 {We describe the deblending algorithm implemented in the \Gaia\ spectroscopic
 pipeline to recover the spectra of overlapping sources, characterise its noise
 properties, throughput and failure modes, and validate it. Introduced for \Gaia\ DR3 and unchanged since, it is
 described here for both \Gaia\ DR3 and \Gaia\ DR4, and validated on Gaia DR3 data.}
 {The signal in each blended window is modelled as a linear combination of the
 contributions of the overlapping sources, weighted by the across-scan line
 spread function. The mixing matrix is pseudo-inverted by singular value
 decomposition and ill-conditioned samples masked. We compare epoch and
 combined radial velocities derived with and without deblended spectra to
 ground-based values.}
 {Deblending amplifies cross-talk noise, the flux standard deviation increasing
 by about 40\,\% for a well-conditioned blend and more as the two across-scan
 peaks approach each other. It introduces no systematic velocity
 offsets, and degrades the precision of epoch radial velocities while improving
 that of combined radial velocities. Roughly 40\,\% of the 2.8 billion CCD spectra processed for
 \Gaia\ DR3 were blended and about half of these could not be deblended.
 Deblending permitted an extra 503\,345 combined radial velocities to be
 published, 1.5\,\% of the total.}
 {Deblending was decisive for the \Gaia\ DR3 radial velocity catalogue and for
 the 999\,645 mean RVS spectra released for the first time, 96\,\% of which
 contain at least one deblended CCD spectrum. It extended radial velocity sky
 completeness to the Galactic bar and increased the epochs available for
 multiplicity and variability studies.}


\maketitle
\nolinenumbers


\section{Introduction}

Spectra observed by the Radial Velocity Spectrometer (RVS) onboard \textit{Gaia} were first published as part of the \textit{Gaia} Photometric Science Alerts, with 27 epoch spectra made available for 12 of these alerts \citep{Seabroke2020}. Mean RVS spectra were published for the first time in \textit{Gaia} Data Release 3 (\Gaia\ DR3). These spectra are extracted, calibrated, and combined by the \textit{Gaia} spectroscopic processing pipeline. The resulting mean RVS spectra are subsequently analysed by the astrophysical parameter pipeline to derive stellar properties \citep{Creevey2023, Recio2023}, which allowed a ``well-behaved'' subset of 999\,645 mean RVS spectra to be officially released. The spectra published in \Gaia\ DR3 are shifted to the rest frame, continuum-normalised, and provided on a uniform wavelength grid ranging from 846 to 870\,nm in steps of 0.01\,nm (2\,401 elements); the sampling adopted for \Gaia\ DR4 differs \citep{DR4-DPACP-241}.

RVS is a slitless spectrograph, causing spectra to overlap.  The amount of overlapping is increased by both {\it Gaia}'s fields of view projecting onto a single focal plane. This is complicated by {\it Gaia}'s data acquisition not being full-frame readout, which requires a windowing scheme to identify the pixels that contain spectra to be read out.  Another complication is that the majority of RVS spectra are collapsed onboard before being read out.  The complexity increases further still with the truncation of overlapping windows prior to readout.

Each CCD row in the focal plane is connected to its own video processing unit (VPU, \citealt{gaia2016}).  The VPUs run the video processing algorithms, one of which is the truncation algorithm for overlapping RVS windows.  {\it Gaia}'s prime contractor, EADS Astrium (later renamed Airbus Defence and Space), which was responsible for the development and implementation of the spacecraft and payload, started designing the VPUs in March 2006.  Therefore, RVS performance predictions published before then \citep{zwitter2003,katz2004,wilkinson2005} did not include the impact of the truncation algorithm on the information recovery from overlapping spectra.

An early version of the VPU truncation algorithm prioritised windows of brighter sources when their RVS spectra overlapped spectra from fainter sources.  A full window (across-scan, AC = 10 pixels) was always assigned to the brighter spectrum.  Depending on the amount of AC overlap, the window of the fainter source could be truncated to be one or two pixels wide in AC, such that it ends up with essentially no signal in it.  This affects the numerical stability of the algorithm used to ``deblend'' blended spectra (the subject of this paper).  It leads to nearly null matrix elements in \citet{seabroke2021} equation 1.   

\citet{allende2008} demonstrated that truncating both overlapping windows such that they have similar AC widths improves the numerical stability of the solution and thus the deblending algorithm's performance.  Consequently, the RVS truncation algorithm was updated pre-launch and the VPUs were launched with this in operation.  \citet{pancino2017} used the deblending errors from \citet{allende2008}, the relative error on the recovered flux, to estimate the impact of crowding when measuring radial velocities ($\VR$) of globular clusters.

The \Gaia\ DR2 processing pipeline did not treat these overlapping spectra, which inadvertently resulted in spurious $\VR$ being published in \Gaia\ DR2 \citep{Boubert2019}. \citet{seabroke2021} later used preliminary \Gaia\ DR3 data, which successfully treated these overlaps, to clean spurious $\VR$ measurements from \Gaia\ DR2.  

Of the approximately 2.8 billion CCD spectra successfully treated by the
\Gaia\ DR3 pipeline, roughly 40\,\% were overlapping. The scope of this paper is
the deblending algorithm itself: its formulation
(Sect.~\ref{sec:algorithm}), its noise properties and failure modes
(Sects.~\ref{sec:filtering} and \ref{sec:noise}), and
its validation against ground-based radial velocities (Sect.~\ref{sec:validation}). The
algorithm described here is that implemented for \Gaia\ DR3 and it is unchanged
in subsequent releases, so this description applies equally to \Gaia\ DR4. We use \Gaia\ DR3
throughout as the validation dataset, because it is the first release in which
deblended spectra were published and therefore the first for which the
algorithm's on-sky performance can be assessed. The quantitative figures quoted
in this paper --- the fraction of blended CCD spectra, the deblending success
rate, the mean fraction of deblended transits per source, and the resulting
gains in radial velocity precision --- are consequently characterisations of
the \Gaia\ DR3 dataset rather than intrinsic properties of the algorithm;
Sect.~\ref{sec:future}
sets out which of them should be expected to carry over to later releases and
which should not. Appendix~\ref{sec:spectra} illustrates the algorithm's impact on a published
data product, the \Gaia\ DR3 mean RVS spectra.

\section{Deblending the RVS spectra}\label{sec:deblending}

\subsection{Deblending algorithm}\label{sec:algorithm}
\begin{figure}[htbp]
    \centering
    \includegraphics[width=1.0\columnwidth]{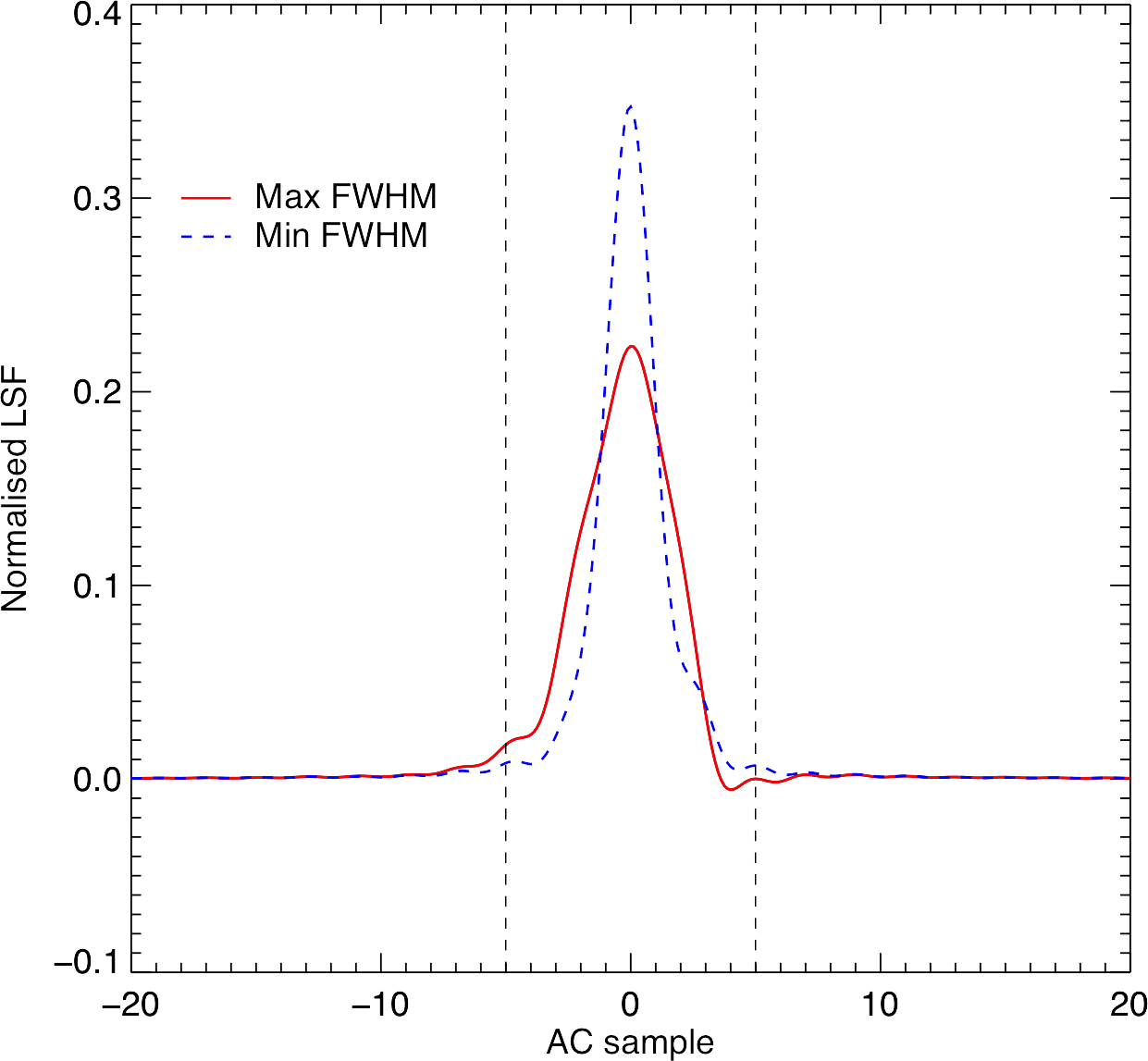}
    \caption{The modelled AC LSF from which the mixing matrix is built, shown at its maximum (solid red) and minimum (dashed blue) FWHM. The curve is the normalised flux that a source deposits in one AL sample as a function of AC sample measured from its own AC peak. Because the profile remains non-zero away from the peak, a source also contributes flux to the windows of its neighbours; the fractions $M_{WN}$ in Eq.~\ref{eq:linear} are obtained by integrating this profile over each window. The vertical dashed lines mark the nominal 10-pixel AC window width.  The LSF is measured out to $\pm(5+2.5)$ AC samples and extrapolated to zero at $\pm20$.}
    \label{fig:ac_lsf}
\end{figure}

RVS spectra are observed as two-dimensional (2D) images on the RVS CCDs. To conserve telemetry, \textit{Gaia}'s windowing scheme collapses most 2D images in the AC direction into a one-dimensional (1D) window in the along-scan (AL) direction prior to readout. Because pixels can nominally be selected only once during readout, 1D windows are truncated. The brightest sources instead retain their 2D windows \citep{cropper2018}, and these are not truncated onboard. Since the deblending described here operates on truncated windows, 2D windows are never deblended, even when the neighbouring source that overlaps them was itself acquired. This is a limitation of the processing rather than of the data, and everything that follows applies to 1D windows. Consequently, the AC profile of the spectrum at each AL sample is lost in the onboard collapse. To separate the flux contributions of overlapping sources, the deblending algorithm must reconstruct this AC profile at each AL sample using the AC line spread function (LSF) and the AC peak position derived from the calibration pipeline (see \citealt{seabroke2021} fig. 6). The AC LSF is measured out to $\pm(5+2.5)$ pixels from the centre of 2D windows and extrapolated to zero at $\pm20$ pixels (see Fig.~\ref{fig:ac_lsf}). 

The total signal in one AL sample for a given window, $S_W$, can be modelled as a linear combination of the integrated signal from each source, $I_N$, and the fraction of that signal contributing to the window, $M_{WN}$:

\begin{equation}
S_W = \sum_N I_N M_{WN}.
\label{eq:linear}
\end{equation}

In matrix notation, this is expressed as:

\begin{equation}
{\rm {\bf S}} = {\rm {\bf M}}{\rm {\bf I}} 
\end{equation}

where {\bf S} is the vector of measured blended fluxes, {\bf I} is the vector of the true deblended fluxes we wish to recover, and {\bf M} is the mixing matrix calculated using the AC LSF. To solve for {\bf I}, the system is pseudoinverted using Singular Value Decomposition (SVD). The matrix {\bf M} is decomposed as:

\begin{equation}
{\rm {\bf M}} = {\rm {\bf U}} {\rm {\bf W}} {\rm {\bf V}}^T
\end{equation}

where {\bf U} and {\bf V} are orthogonal matrices, and {\bf W}  is a diagonal matrix containing the singular values $w_j$. The deblended fluxes are then recovered via the pseudoinverse:

\begin{equation}
{\rm {\bf I}}  = {\rm {\bf V}}  {\rm {\bf W}} ^{-1} {\rm {\bf U}}^T {\rm {\bf S}}.
\end{equation}

Window geometry changes only at macrosample boundaries (units of either 105 or 108 AL samples). The algorithm groups overlapping macrosamples into a ``cluster'' and applies this inversion. To avoid introducing steps in the AL direction, the deblended solution is ultimately truncated back to the nominal 10-pixel AC window width, with extrapolated AC LSF flux losses accounted for when calculating the expected \textit{Gaia} magnitude  ($G_{\textrm{RVS}}$).

\subsection{Filtering}\label{sec:filtering}
\begin{figure*}
    \centering
   \includegraphics[width=1.0\textwidth]{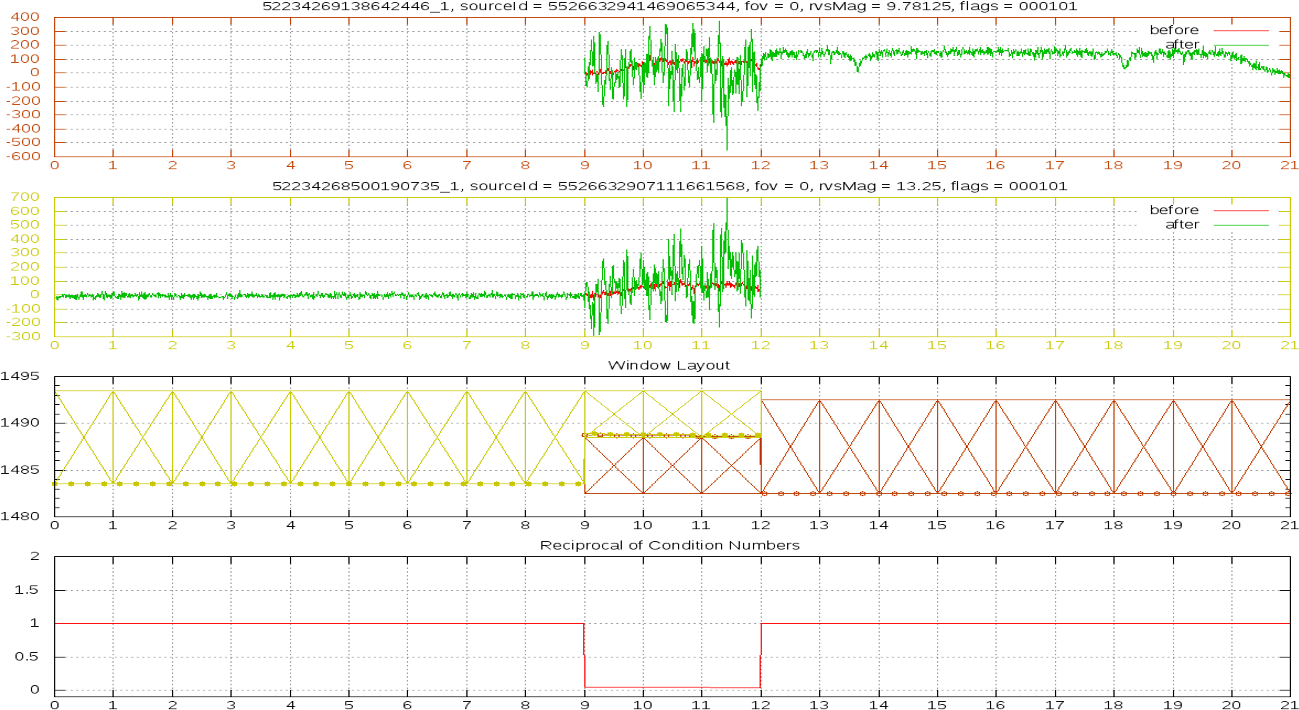}
    \caption{Diagnostic plot of an ill-conditioned blend.  The top two panels plot the measured fluxes before deblending ('before'), visible only in deblended macrosamples, and the 'after' flux, visible in all macrosamples. The colours of the axes in the top two panels correspond to the window geometry in the third panel down.  This displays which macrosamples (x-axis) are overlapping and by how much in AC (y-axis).  In the overlap region, the track of the AC peak of each spectrum is shown as coloured dots, while outside of it, the dots have no meaning. The RCN is plotted in the bottom panel.}
    \label{fig:ill_conditioned}
\end{figure*}

The SVD matrix inversion does not always produce a numerically stable solution. Instability typically occurs when the AC peaks of two overlapping spectra are too close together in the AC direction (see Fig.~\ref{fig:ill_conditioned}). This causes the condition number of the matrix to become too large, meaning its reciprocal (RCN) approaches the machine precision ($10^{-16}$). All AL samples with an RCN $< 0.5$ are flagged as ill-conditioned and masked. If more than 300 samples within a single spectrum are flagged, the entire spectrum is excluded from downstream processing.  Both limits are configurable pipeline parameters rather than properties of the
algorithm. The value $\mathrm{RCN} < 0.5$ was adopted for \Gaia\ DR3 and retained for
\Gaia\ DR4; it balances the number of samples recovered against the amount of
amplified cross-talk noise admitted with them, and is kept under review for
future releases (see Sect.~\ref{sec:future}).

Similarly, a cluster can be incomplete because one of the overlapping spectra was never transmitted: onboard resource limits cause whole spectra to be deleted in high-density regions such as Galactic plane scans, and the macrosamples of a deleted spectrum are consequently absent from the telemetry. Without them the mixing matrix cannot be built, so the entire cluster is flagged as requiring deblending but is left undeblended and subsequently filtered out.

\subsection{Noise and flux uncertainties}\label{sec:noise}
\begin{figure*}
    \centering
   \includegraphics[width=1.0\textwidth]{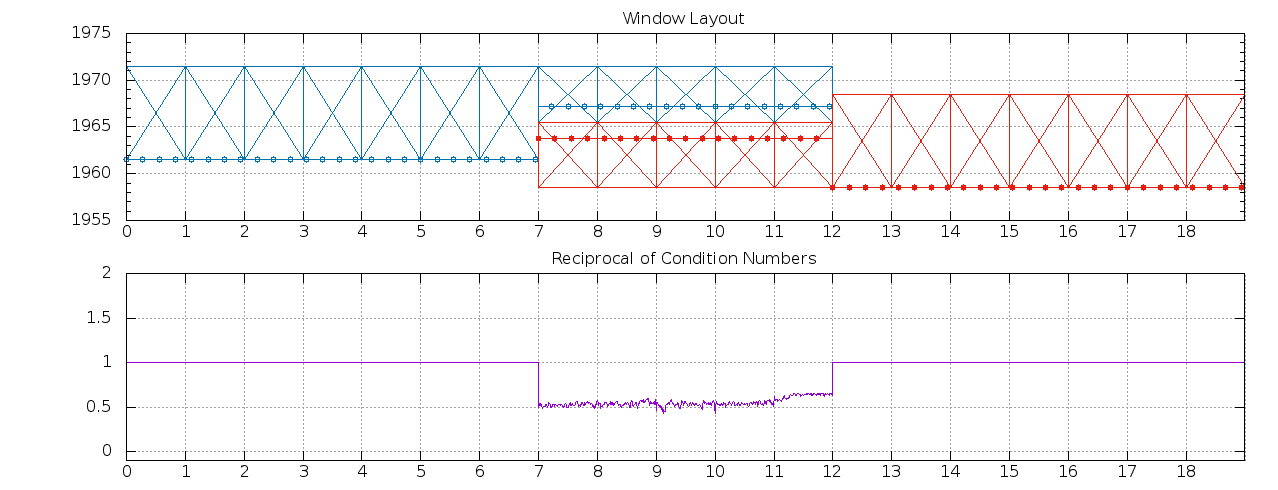}
\includegraphics[width=0.49\textwidth]{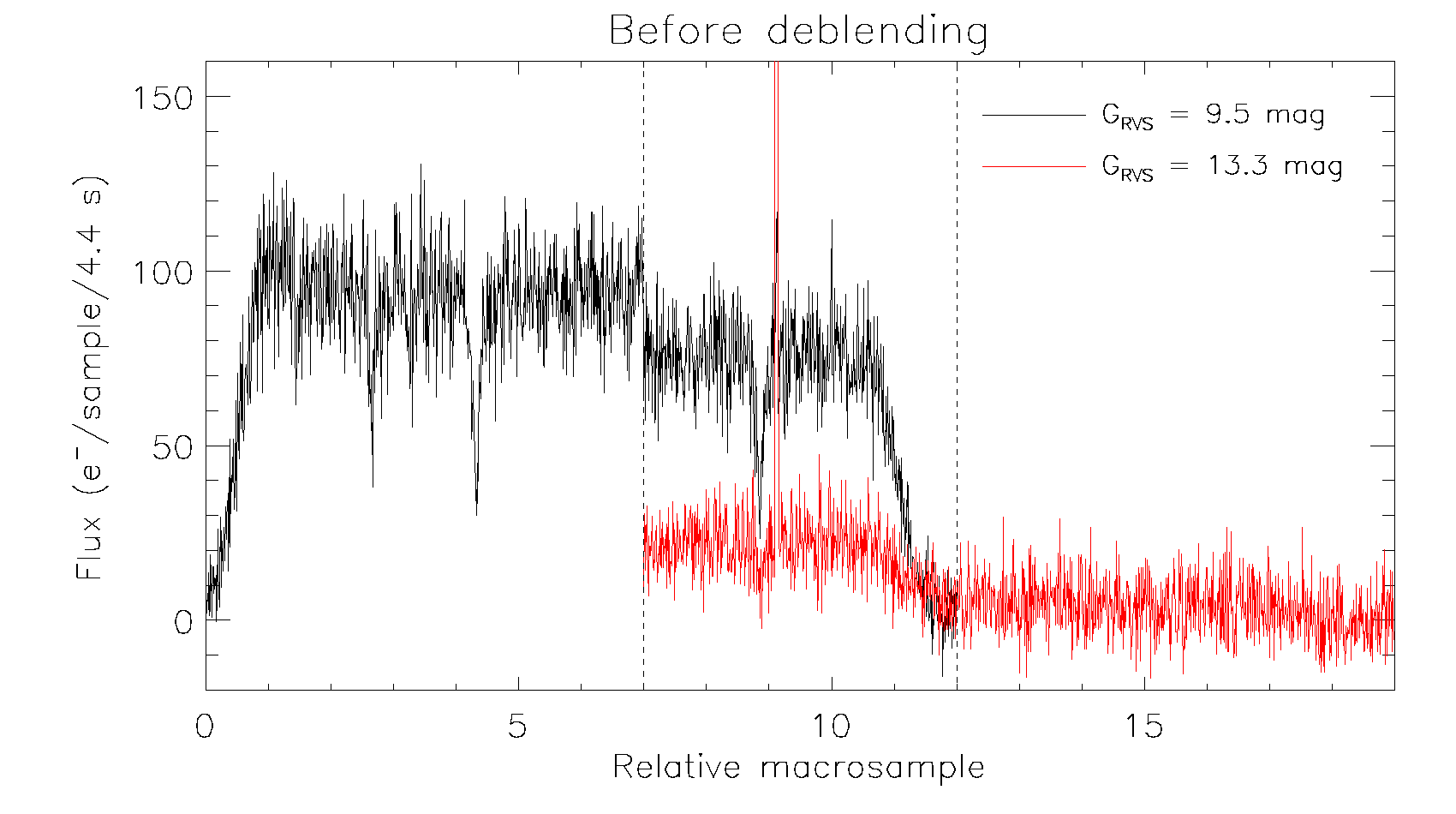}
\includegraphics[width=0.49\textwidth]{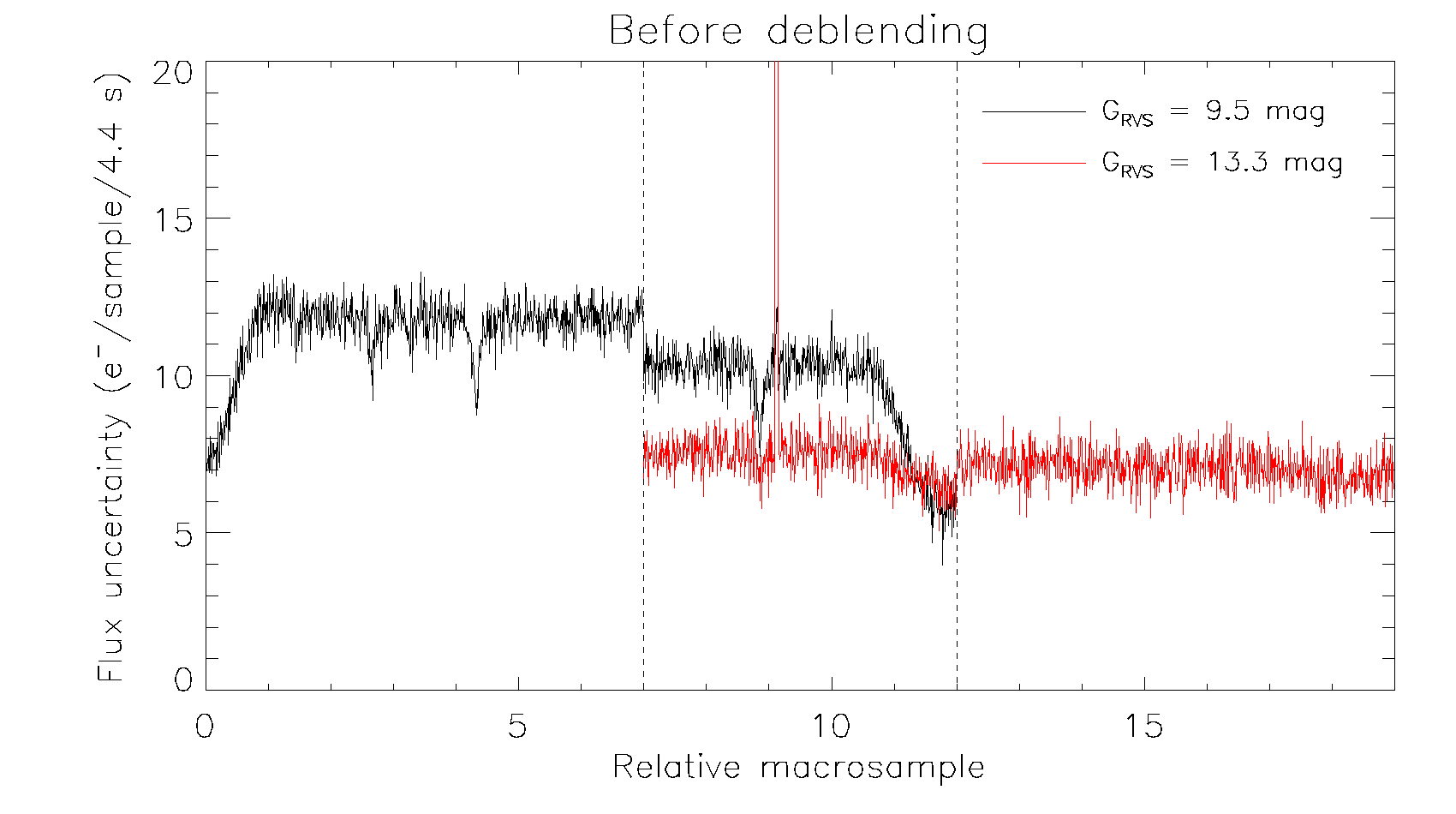}
\includegraphics[width=0.49\textwidth]{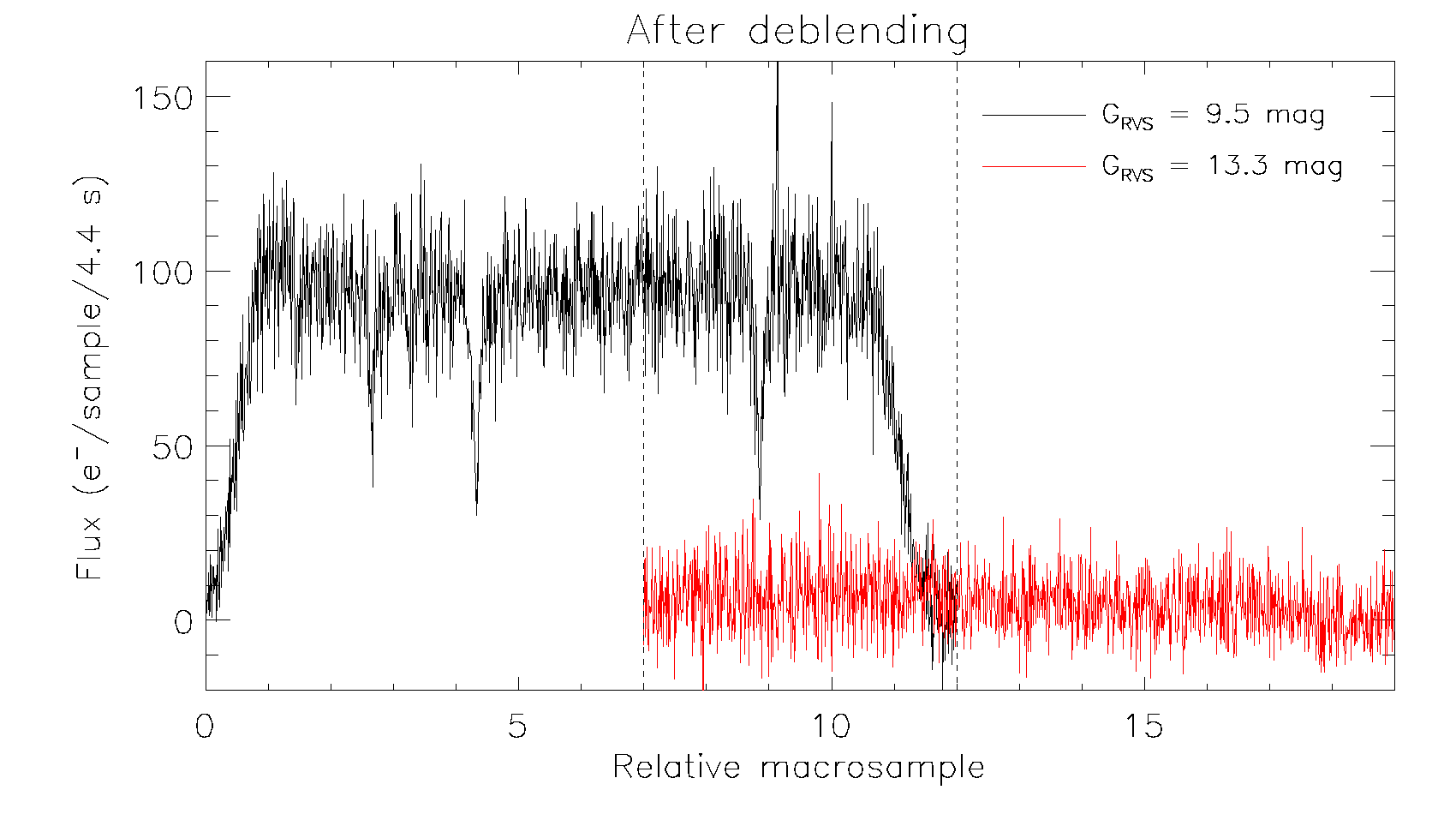}
\includegraphics[width=0.49\textwidth]{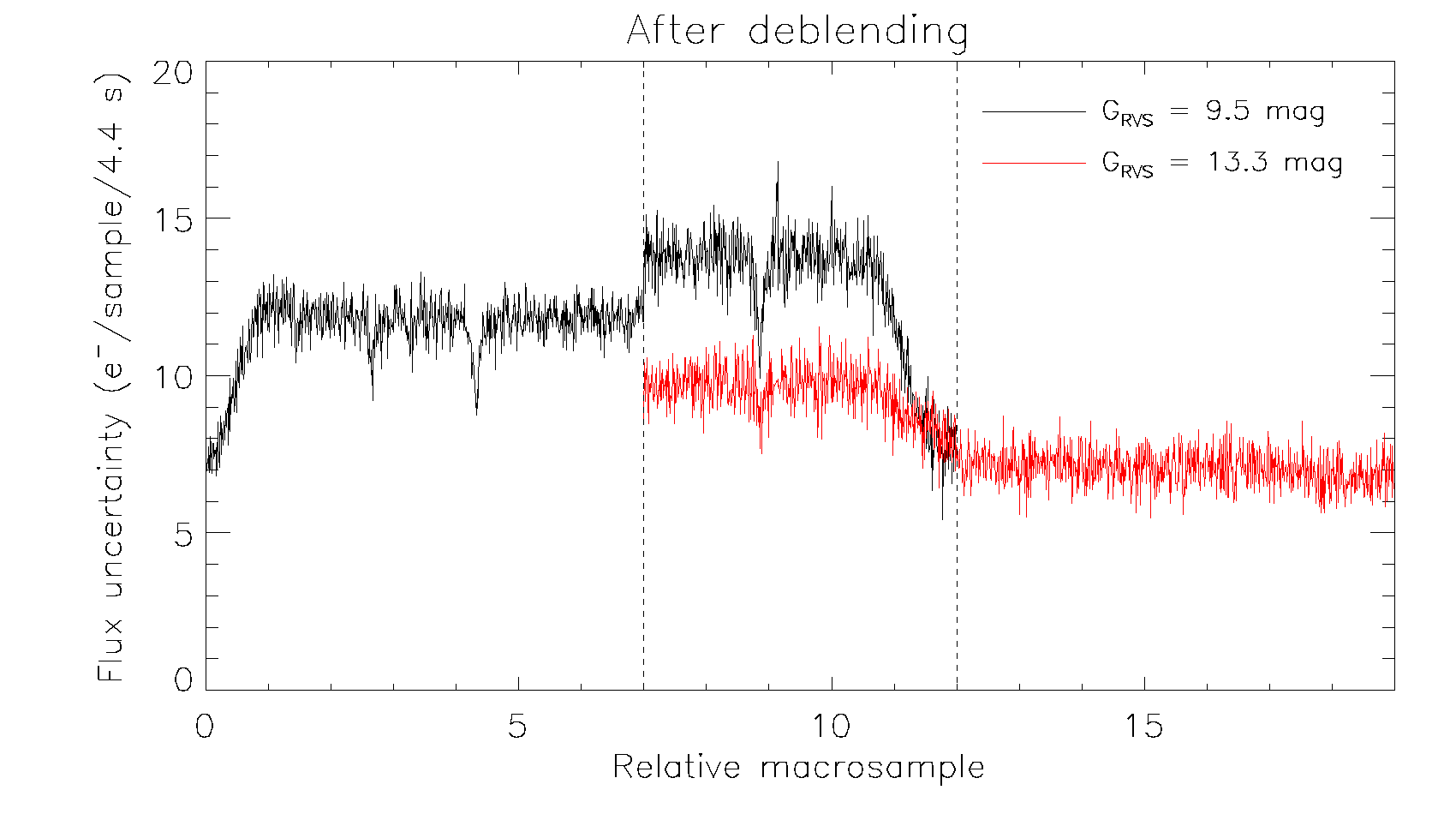}
    \caption{Diagnostic plot of a well-conditioned blend.  The top two panels are the same as the bottom two panels in Fig.~\ref{fig:ill_conditioned}.  The bottom four panels show the flux (left panels) and flux uncertainties (right panels) from the windows in the top two panels, both before (upper panels) and after (lower panels) deblending.}
    \label{fig:well_conditioned}
\end{figure*}

It is visually and mathematically apparent that deblended fluxes are significantly noisier than unblended fluxes (see Fig.~\ref{fig:well_conditioned}). For a well-conditioned blend, the standard deviation of the deblended flux increases by a factor of approximately $\sqrt{2}$ compared to the blended flux. This increase is expected: calculating the unblended flux relies on a single observed signal, whereas the deblended flux calculation relies on the linear combination of multiple signals and their propagated uncertainties through the matrix inversion.

While Poisson noise governs the initial uncertainty of the raw fluxes in $S$, the final uncertainty of the deblended target is dominated by the mathematical amplification of cross-talk noise during the matrix inversion. Assuming the measurement uncertainties in the observed windows are independent, the covariance matrix of the observed fluxes is a diagonal matrix {\bf C}$_S$. The covariance matrix of the deblended fluxes, {\bf C}$_I$, is derived through standard uncertainty propagation of the pseudoinverse:

\begin{equation}
{\rm {\bf C}}_I = ({\rm {\bf V}} {\rm {\bf W}}^{-1} {\rm {\bf U}}^T) {\rm {\bf C}}_S ({\rm {\bf V}} {\rm {\bf W}}^{-1} {\rm {\bf U}}^T)^T.
\end{equation}

Because {\bf W}$^{-1}$ contains the terms $1/w_j$, the variance of the deblended fluxes (the diagonal elements of {\bf C}$_I$) scales with $1/w_j^2$. Therefore, when overlapping spectra have AC peaks that are close together, the singular values $w_j$ become small, causing the noise to increase. For fainter targets, this matrix amplification term overshadows the intrinsic Poisson noise of the source.

\subsection{Validation using radial velocities}\label{sec:validation}

\subsubsection{Epoch $\VR$}

\begin{figure}[htbp]
    \centering
 \includegraphics[width=1.0\columnwidth]{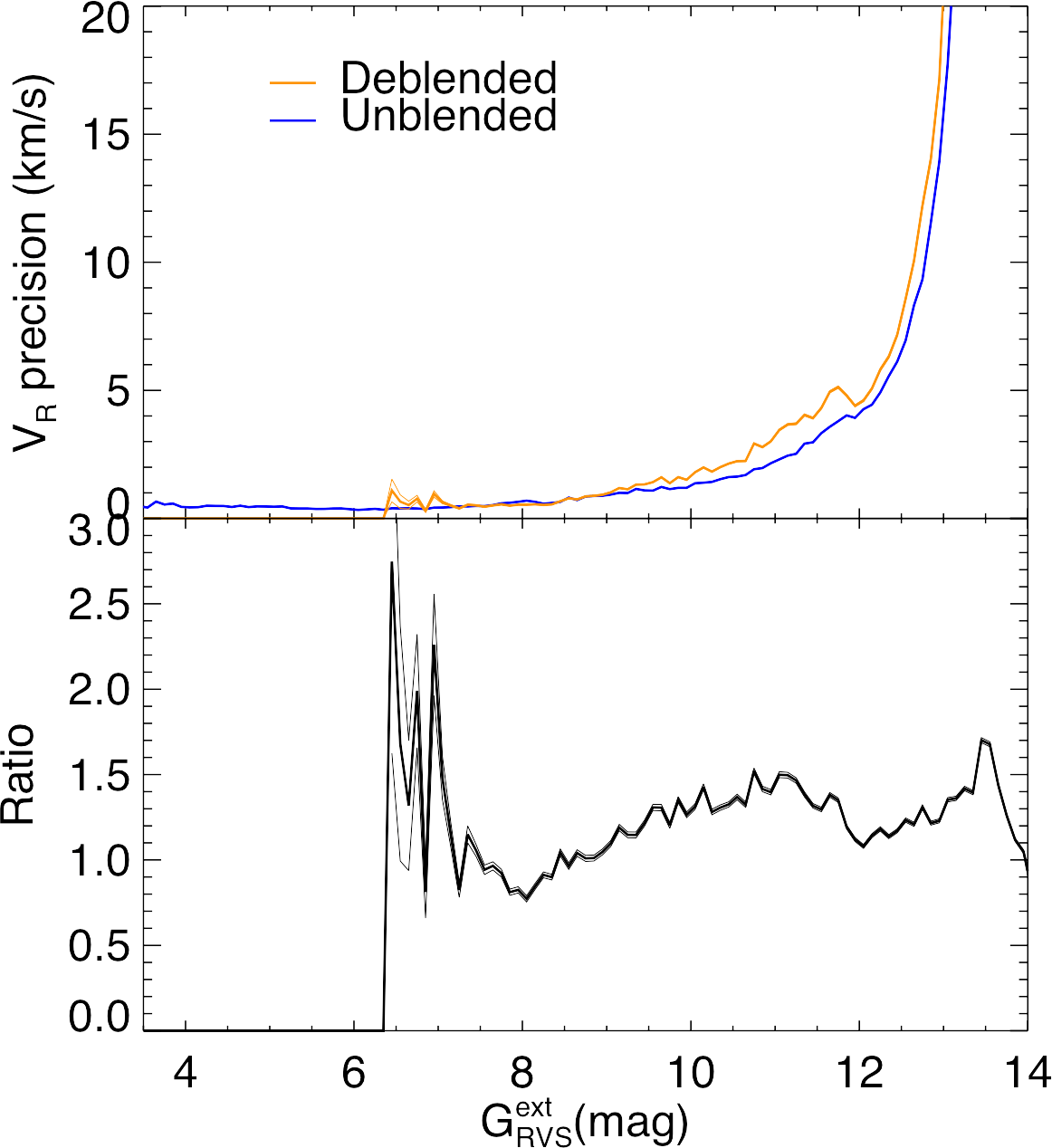}
    \caption{External epoch $\VR$ precision as a function of $G_{\mathrm{RVS}}^{\mathrm{ext}}$, split into deblended and unblended epoch spectra. The precision is computed in fixed bins of 0.1\,mag. The deblended curve begins only at $G_{\mathrm{RVS}}^{\mathrm{ext}} \approx 6.4$\,mag because brighter sources retain 2D windows, which are never deblended (Sect.~\ref{sec:algorithm}). The lower panel shows the ratio of the two curves of the upper panel, deblended over unblended; it is close to constant across the magnitude range, so the relative penalty of deblending depends only weakly on brightness, even though the absolute separation between the curves grows towards the faint end. The uncertainties on the precisions are plotted as thinner lines, and are visible only at the bright end of each panel and not at all for the unblended line in the upper panel.}
    \label{fig:precision_vs_gext}
\end{figure}

\begin{figure}[htbp]
    \centering
\includegraphics[width=1.0\columnwidth]{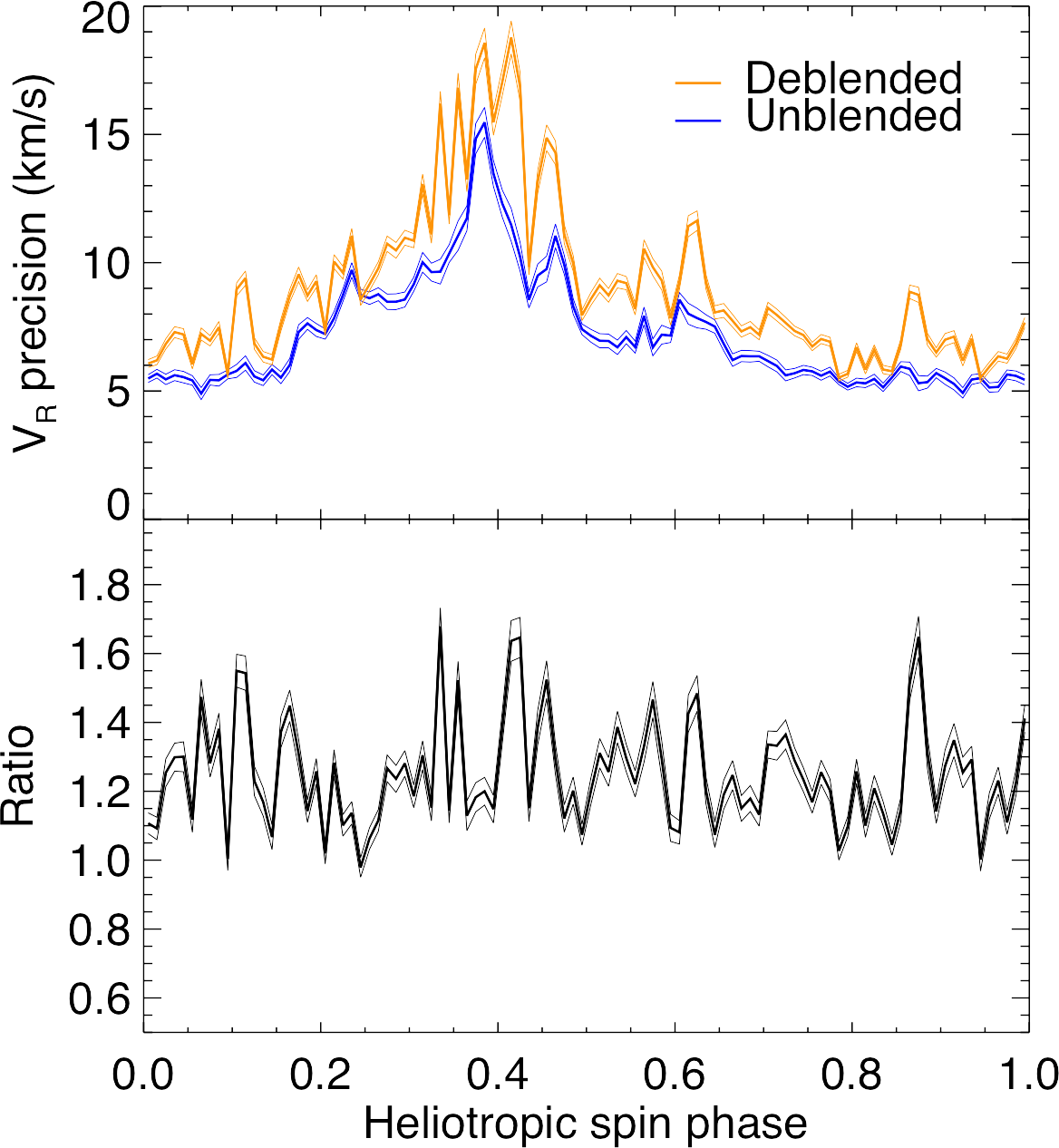}
    \caption{External epoch $\VR$ precision with $12 < G_{\mathrm{RVS}}^{\mathrm{ext}} < 13$\,mag as a function of heliotropic spin phase, split into deblended and unblended epoch spectra. The precision is computed in fixed bins of 0.01 in phase. The lower panel shows the ratio of the two curves of the upper panel, deblended over unblended. The uncertainties on the precisions are plotted as thinner lines.}
    \label{fig:precision_vs_spin}
\end{figure}

\begin{figure}[htbp]
    \centering
\includegraphics[width=1.0\columnwidth]{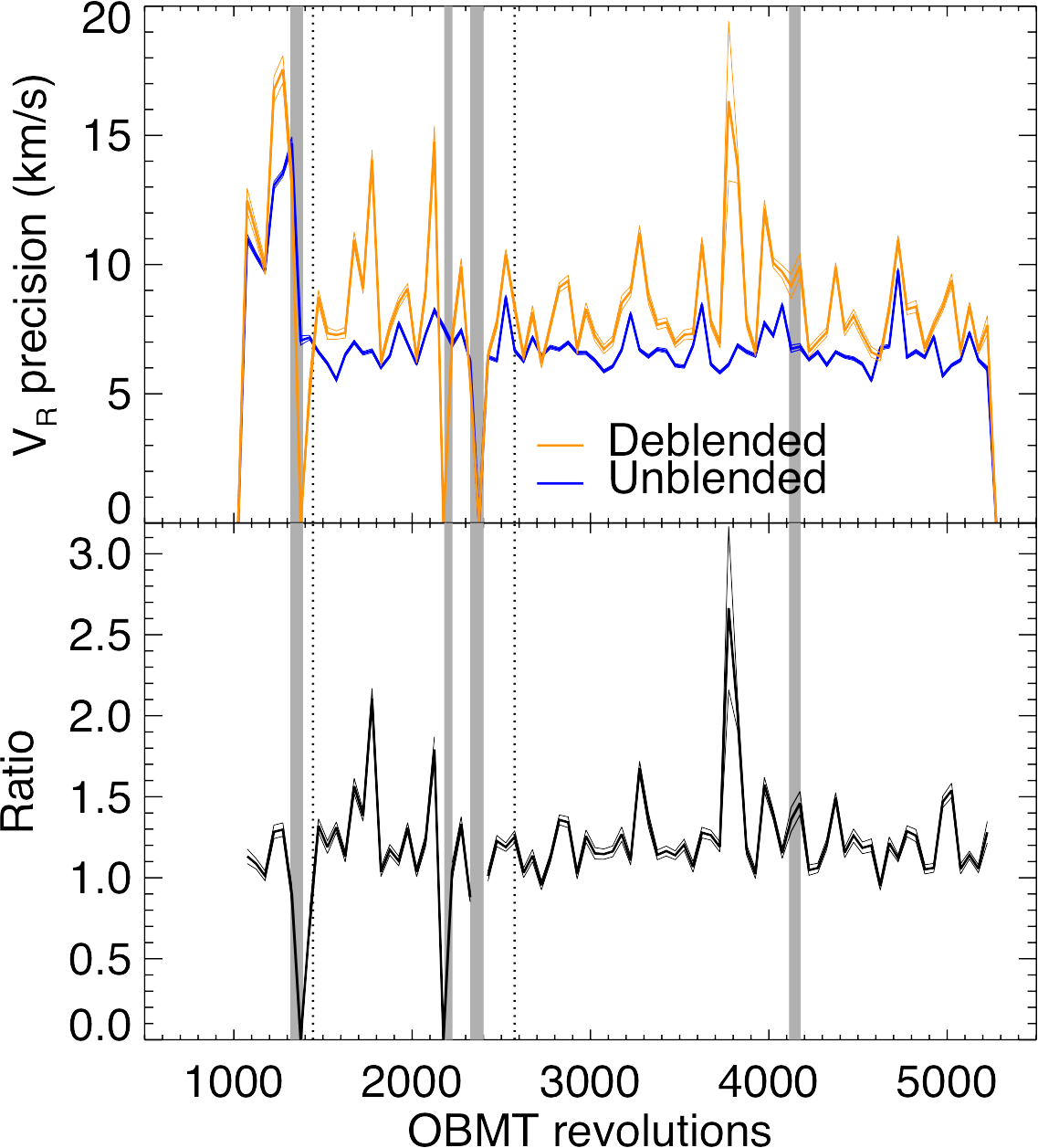}
    \caption{External epoch $\VR$ precision with $12 < G_{\mathrm{RVS}}^{\mathrm{ext}} < 13$\,mag as a function of OBMT revolutions covering the \Gaia\ DR3 time range, split into deblended and unblended epoch spectra. The grey regions delineate \textit{Gaia}'s decontamination campaigns, which are excluded from the processing pipeline. The vertical dotted lines indicate re-focusings. The precision is computed in fixed bins of 50 revolutions. The lower panel shows the ratio of the two curves of the upper panel, deblended over unblended. The intervals in which the ratio approaches zero fall within the decontamination campaigns; too few deblended transits remain there for the ratio to be meaningful, and those intervals should be disregarded. The uncertainties on the precisions are plotted as thinner lines.}
    \label{fig:precision_vs_obmt}
\end{figure}

\begin{figure}[htbp]
    \centering
\includegraphics[width=1.0\columnwidth]{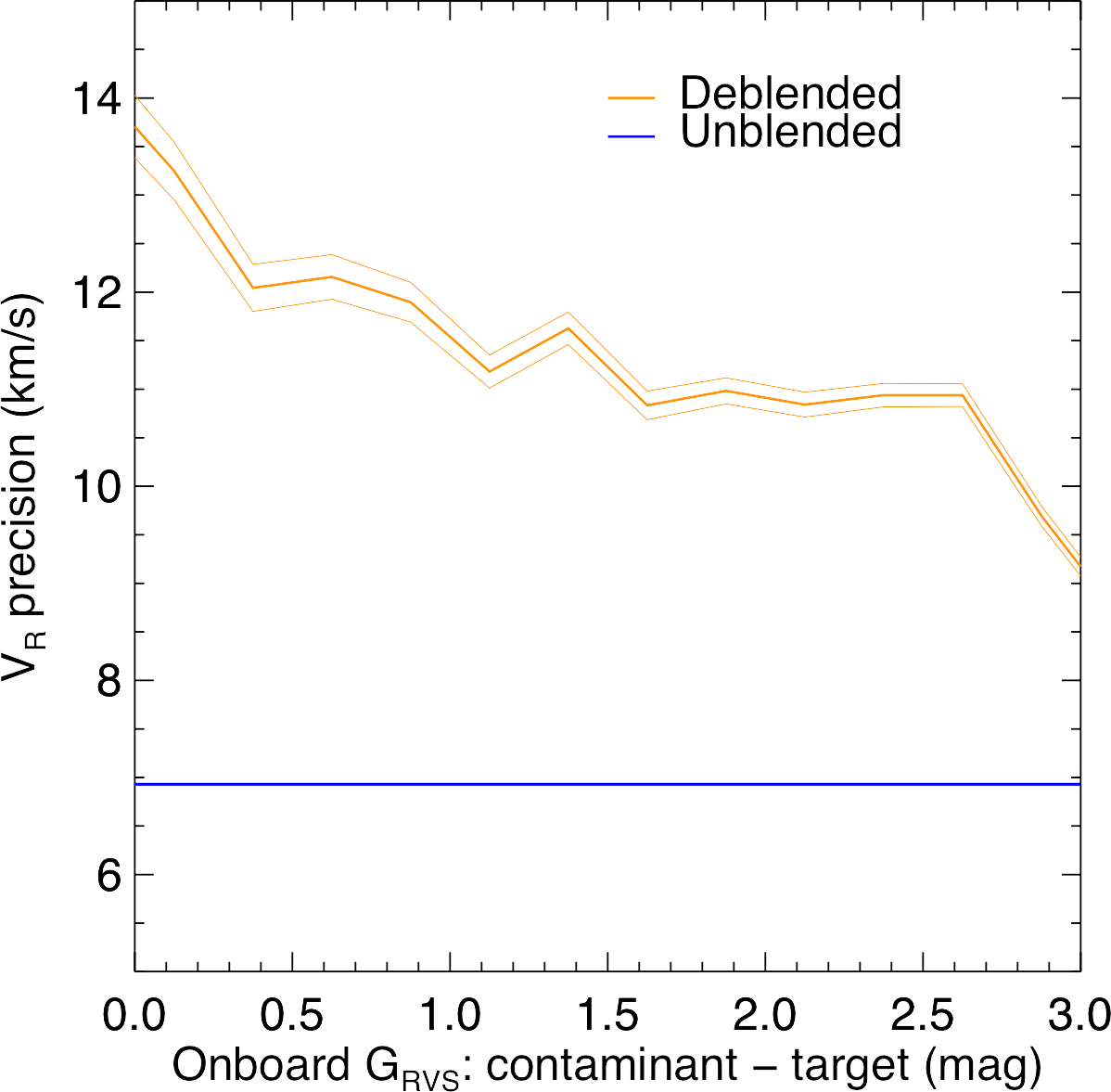}
    \caption{External epoch $\VR$ precision with $12 < G_{\mathrm{RVS}}^{\mathrm{ext}} < 13$\,mag as a function of the difference in brightness between the target and the contaminant in the blend ($\Delta \mathrm{mag}$). This can be plotted for the deblended sample only, so the median of the precision is plotted for the unblended sample and the ratio of the two is not plotted. The restriction to $\Delta \mathrm{mag} \le 3$ applies to this figure only, not to Figs.~\ref{fig:precision_vs_spin} and \ref{fig:precision_vs_obmt}. The uncertainties on the precisions are plotted as thinner lines, but are not visible for the unblended line.}
    \label{fig:precision_vs_deltamag}
\end{figure}

To validate the algorithm, epoch $\VR$ measurements were compared to ground-based data taken from the compilation of external radial velocity catalogues assembled for \Gaia\ DR3 validation \citep{Katz2023}, using the APOGEE subset \citep{abolfathi2018}. The stars in this reference sample are radial velocity constant, the standard deviation of their multiple ground-based $\VR$ measurements being $< 1$\,km\,s$^{-1}$, so that a single reference velocity per star can be compared against each of its transits. Approximately 1\% of transits involve a mixture of unblended and deblended CCD spectra; to simplify the interpretation, these mixed transits were excluded from the validation. The magnitude interval $12 < G_{\mathrm{RVS}}^{\mathrm{ext}} < 13$\,mag used in Figs.~\ref{fig:precision_vs_spin} to \ref{fig:precision_vs_deltamag} was chosen as the compromise that retains a large number of sources and transits while the epoch $\VR$ precision remains moderate, since beyond $G_{\mathrm{RVS}}^{\mathrm{ext}} \approx 13$\,mag it degrades rapidly (Fig.~\ref{fig:precision_vs_gext}). It contains 401\,353 transits, of which 340\,737 are wholly unblended and 58\,909 wholly deblended, the remainder being the mixed transits excluded above. The distribution of $G_{\mathrm{RVS}}^{\mathrm{ext}}$ across the interval is close to flat and the two samples are well matched within it, their median magnitudes being 12.507 and 12.524\,mag respectively, so that the comparison between them is not affected by a difference in target brightness. Throughout this section the external precision is the robust dispersion of the residuals between the \Gaia\ epoch $\VR$ and the ground-based value, computed as described in \citet[][Sect.~5.3]{katz2019}. The magnitude $G_{\mathrm{RVS}}^{\mathrm{ext}}$ is an external estimate of the RVS magnitude, that is one derived from the other \Gaia\ instruments rather than measured from the RVS spectrum itself: it is obtained from the \Gaia\ DR3 \texttt{phot\_g\_mean\_mag} and \texttt{phot\_rp\_mean\_mag} using the transformation given in \citet{Sartoretti2023}. 

The accuracy of the deblended epoch $\VR$ is consistent with the unblended measurements, confirming that the deblending algorithm introduces no systematic velocity offsets. However, due to the amplified noise inherent to the matrix inversion, the external $\VR$ precision is predictably worse for deblended transits across the magnitude range (Fig.~\ref{fig:precision_vs_gext}). The precision of both samples varies with \Gaia's heliotropic spin phase (Fig.~\ref{fig:precision_vs_spin}), the angle measuring the continuous six-hour rotation of the spacecraft relative to the position of the Sun \citep{lindegren2016}, and with time along the mission (Fig.~\ref{fig:precision_vs_obmt}). Both figures show the same pattern: the deblended curve lies above the unblended one everywhere, and the two degrade together at the same spin phases and during the same intervals of OBMT. The structure common to both samples is therefore not caused by deblending. It is driven by the straylight pattern, which is fixed in the heliotropic frame, and by scans of the Galactic plane, where the increased unresolved starlight leads to underestimated background levels in the straylight map. What the deblended sample adds is a roughly constant offset on top of this common variation, so that the largest absolute differences occur where the precision of both samples is worst.

Dividing the deblended curve by the unblended one separates the penalty of deblending from the variation common to both. As a function of heliotropic spin phase, the two curves of the upper panel of Fig.~\ref{fig:precision_vs_spin} each vary by about a factor of three between their minimum and the peak near phase 0.4, whereas their ratio, in the lower panel, remains close to constant. The straylight pattern therefore degrades the deblended and the unblended epoch spectra in the same proportion. The ratio as a function of OBMT (lower panel of Fig.~\ref{fig:precision_vs_obmt}) is likewise close to constant over most of the mission, apart from isolated excursions: those in which it approaches zero fall within the decontamination campaigns, where too few deblended transits remain for the ratio to be meaningful, and should be disregarded, while the origin of the positive excursions, the largest of which does not coincide with a Galactic plane scan, is not established.

Three limitations apply to these ratios. The first concerns magnitude: they are derived for $12 < G_{\mathrm{RVS}}^{\mathrm{ext}} < 13$\,mag, although the lower panel of Fig.~\ref{fig:precision_vs_gext} shows the ratio to be close to constant across the magnitude range. The absolute separation between the two curves grows towards the faint end while the relative penalty does not, as would be expected if both samples are dominated by photon noise and deblending degrades the effective signal-to-noise by a roughly fixed factor.

The second is that they describe only those blends that could be deblended: as set out in Sect.~\ref{sec:throughput}, blends whose secondary window was not transmitted, and those too ill-conditioned to pass the RCN threshold, are excluded from the processing and hence from these statistics, and this censoring is strongest in the crowded regions where deblending is hardest, which may also contribute to the absence of a clear plane-scan signature in the lower panel of Fig.~\ref{fig:precision_vs_obmt}.

The third is that the two samples are not drawn from the same regions of the sky. No constraint was placed on source identifier when they were defined, so a given star can and usually does contribute transits to both. What differs is where those transits were obtained: a transit is deblended preferentially in a crowded field and unblended preferentially outside one, so the deblended sample is weighted towards dense regions and the unblended sample towards sparse ones. The two therefore sample different backgrounds and, to some extent, different stellar populations. Their median magnitudes agree to 0.02\,mag (Sect.~\ref{sec:validation}), which removes the most obvious systematic, but no control was applied for the difference in sky distribution.

The external precision is also strongly dependent on the magnitude difference ($\Delta \mathrm{mag}$) between the target and the contaminant. As illustrated in Fig.~\ref{fig:precision_vs_deltamag}, the precision of the deblended spectra improves as $\Delta \mathrm{mag}$ increases (i.e., as the contaminant becomes progressively fainter relative to the target). By $\Delta \mathrm{mag} = 3$ the precision of the deblended targets approaches that of the unblended sample. The range of $\Delta \mathrm{mag}$ that can be probed is, however, bounded from above, and the bound is physical rather than a choice. A contaminant contributes a blend only if it was itself acquired by the RVS, which requires an onboard\footnote{The \Gaia\ onboard RVS magnitude is obtained by the onboard software from red-photometer spectra when these are not saturated, and otherwise from the astrometric images \citep{Sartoretti2023}.} $G_{\mathrm{RVS}} \lesssim 16.2$\,mag. For a target at the faint edge of the validation sample, $G_{\mathrm{RVS}}^{\mathrm{ext}} = 13$\,mag, the faintest contaminant that can exist therefore corresponds to $\Delta \mathrm{mag} \approx 3.2$, whereas a target at the bright edge, $G_{\mathrm{RVS}}^{\mathrm{ext}} = 12$\,mag, can have contaminants out to $\Delta \mathrm{mag} \approx 4.2$. Beyond $\Delta \mathrm{mag} \approx 3$ the faint targets progressively drop out of the sample, so that the surviving blends belong to increasingly bright targets and the apparent precision improves for that reason alone. Fig.~\ref{fig:precision_vs_deltamag} is therefore restricted to $\Delta \mathrm{mag} \le 3$, over which the target magnitude distribution remains consistent. A consequence is that the figure cannot show the value of $\Delta \mathrm{mag}$ at which the deblended precision becomes indistinguishable from the unblended one; it establishes only that the two approach each other by the edge of the accessible range. 

\subsubsection{Combined $\VR$}
\begin{figure}[htbp]
    \centering
\includegraphics[width=1.0\columnwidth]{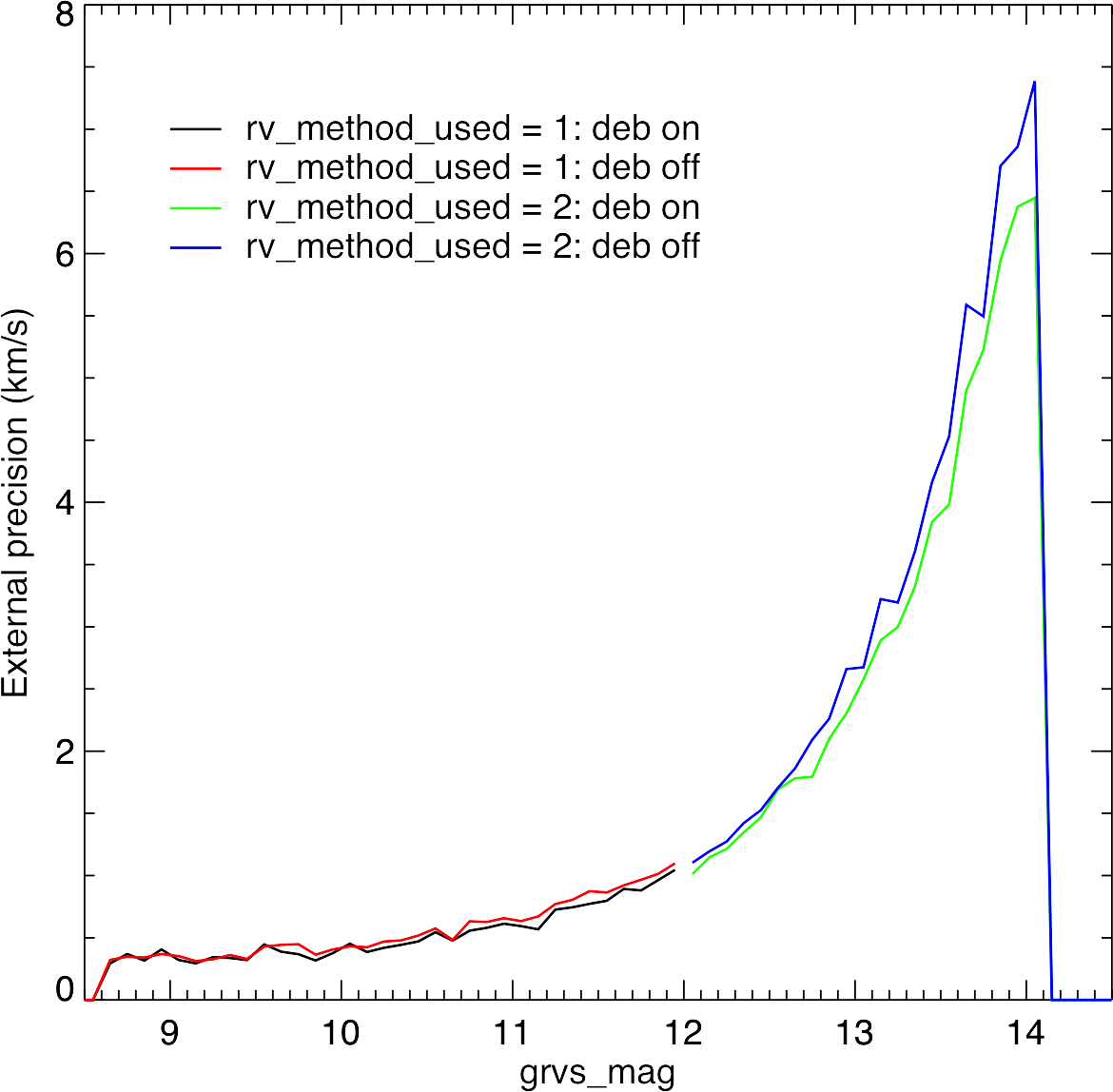}
    \caption{External combined $\VR$ precision as a function of \texttt{grvs\_mag} with deblending ('deb') switched on and off.}
    \label{fig:combined_vr_precision}
\end{figure}

While deblending worsens the precision of individual epoch spectra, the inclusion of these deblended transits significantly improves the precision of the final combined $\VR$ (see Fig.~\ref{fig:combined_vr_precision}). The addition of these recovered epochs contributes more total signal than noise to the combination. On average, deblended epochs account for 22\% of a source's total transits, and the gain in combined $\VR$ precision scales positively with this ratio.

\subsubsection{Impact on the \Gaia\ DR3 radial velocity catalogue}

Because the inclusion of deblended spectra improves the precision of both the combined $\VR$ and the combined mean spectra, the algorithm is fully integrated into the operational pipelines. This decision allows an additional 503\,345 sources to have their combined $\VR$ published (1.5\% of the total) in \Gaia\ DR3.

\begin{figure}[htbp]
    \centering
\includegraphics[width=1.0\columnwidth]{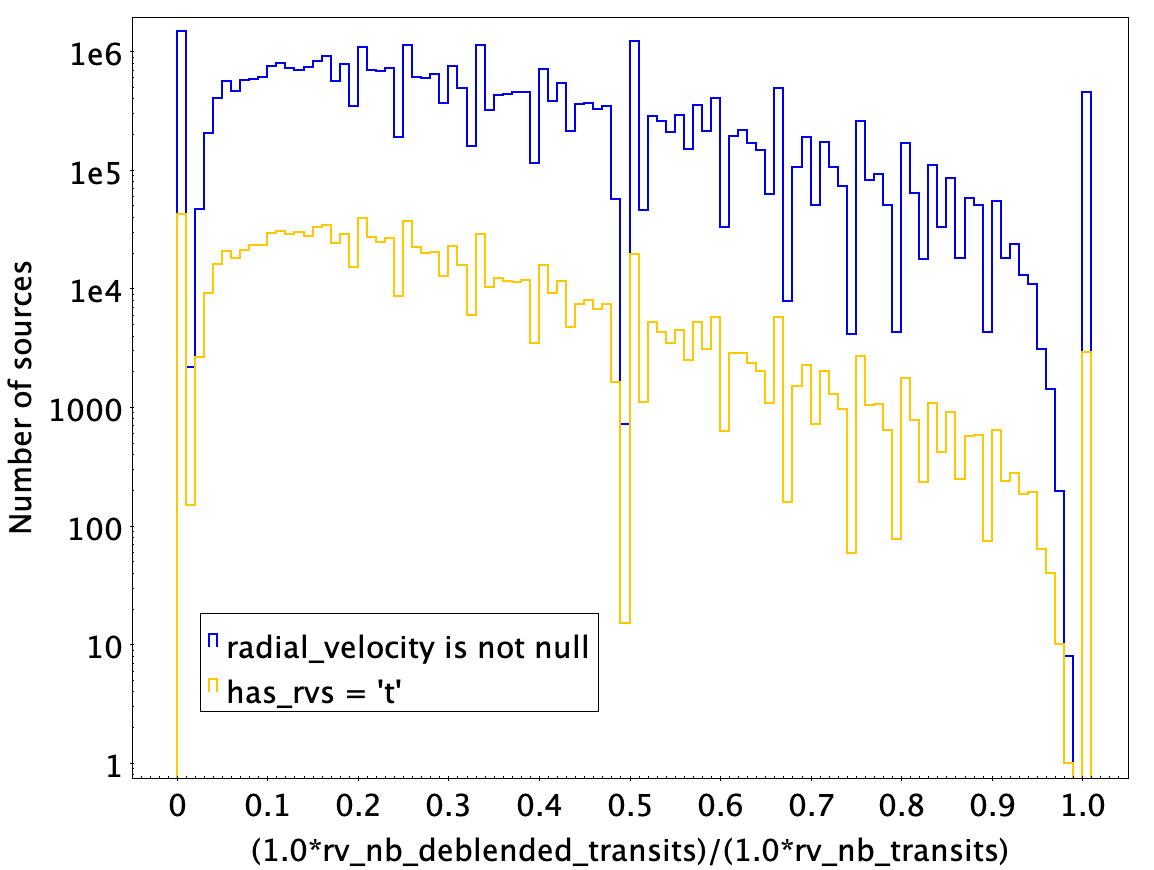}
    \caption{Histogram of the distribution of the number of deblended transits (\texttt{rv\_nb\_deblended\_transits}) divided by the total number of transits per source (\texttt{rv\_nb\_transits}).}
    \label{fig:histogram_deblended}
\end{figure}

Furthermore, it provides downstream analysis pipelines with a significantly larger number of epochs. Although individual epoch $\VR$ measurements are not published as a standalone catalogue in \Gaia\ DR3, the variability pipeline publishes epoch $\VR$ measurements in the \Gaia\ DR3 archive for 785 Cepheids \citep{Ripepi2023}, 1097 RR Lyrae \citep{Clementini2023} and 43\,298 other variable stars \citep{eyer2023}.  The Focused Product Release publishes epoch $\VR$ measurements for 9614 long-period variables and 231\,767 other variable stars \citep{Trabucchi2023}.  17 epoch $\VR$ measurements of \Gaia\ Black Hole 3 are published \citep{bh3rvs2024}.   \Gaia\ DR3 does record how much deblending contributed to each source: \texttt{gaia\_source} publishes \texttt{rv\_nb\_deblended\_transits}, the number of transits among \texttt{rv\_nb\_transits} for which at least one of the three RVS CCD spectra was deblended, and the \texttt{rvs\_mean\_spectrum} table gives the corresponding CCD counts \texttt{deblended\_ccds} and \texttt{combined\_ccds}. These are the quantities used throughout this paper (e.g. Fig.~\ref{fig:histogram_deblended}). What \Gaia\ DR3 does not provide is a per-transit identification: given a particular epoch $\VR$ in the tables above, the user cannot tell whether that specific epoch was among the deblended ones. Per-transit flags are available in \Gaia\ DR4 \citep{DR4-DPACP-241}.

\begin{figure*}
    \centering
    \includegraphics[width=0.49\textwidth]{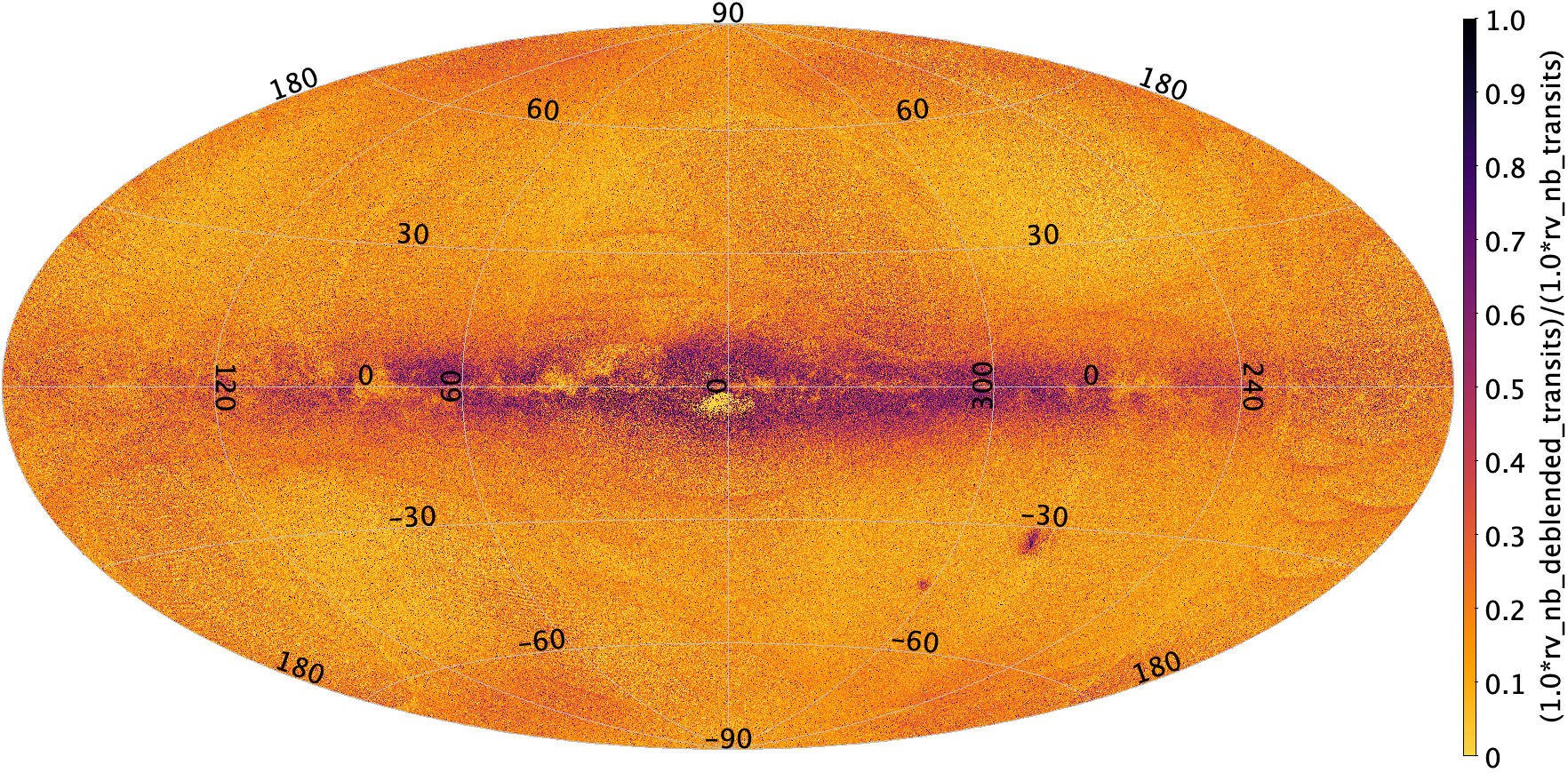}
\includegraphics[width=0.49\textwidth]{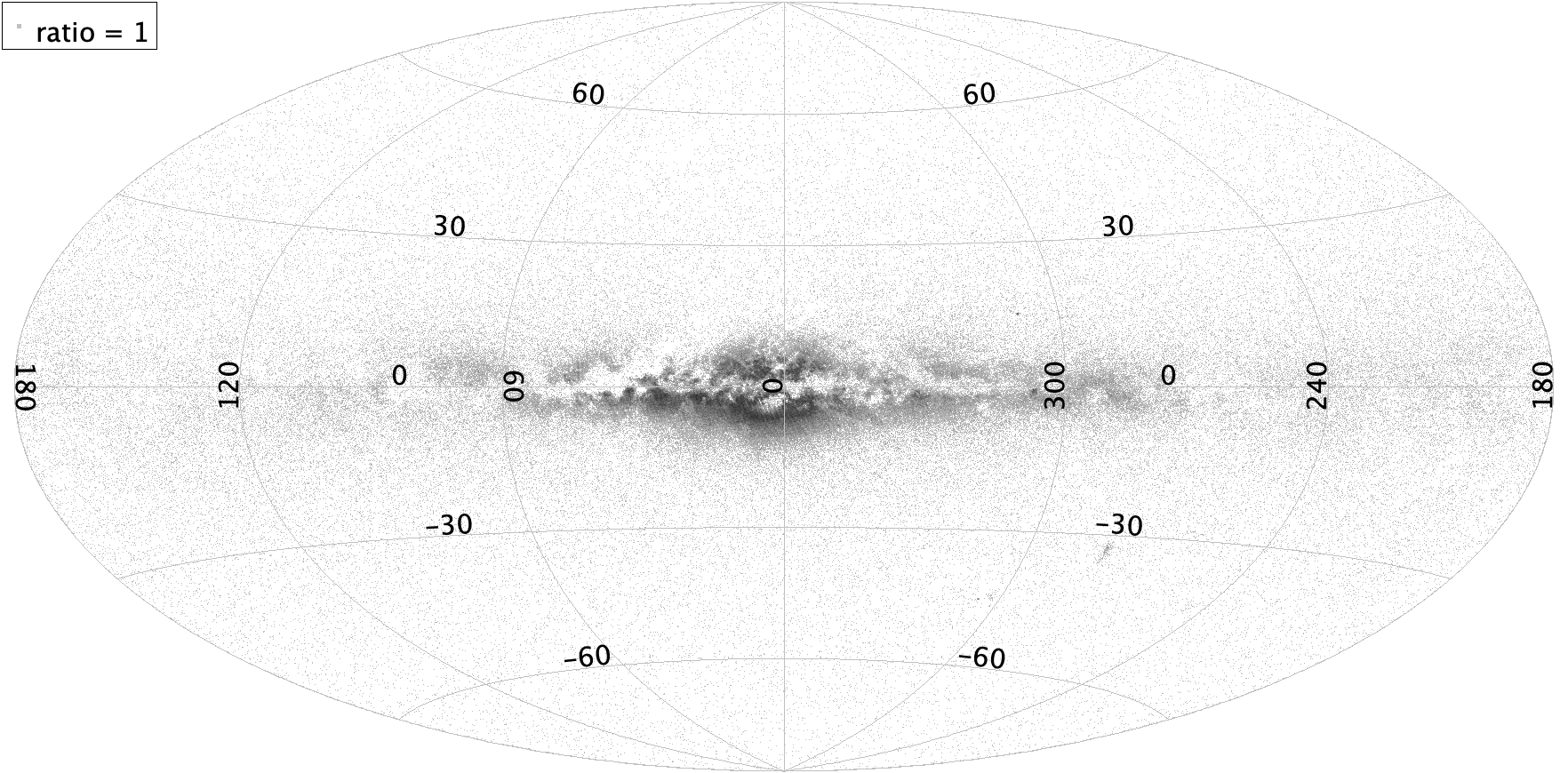}
\includegraphics[width=0.49\textwidth]{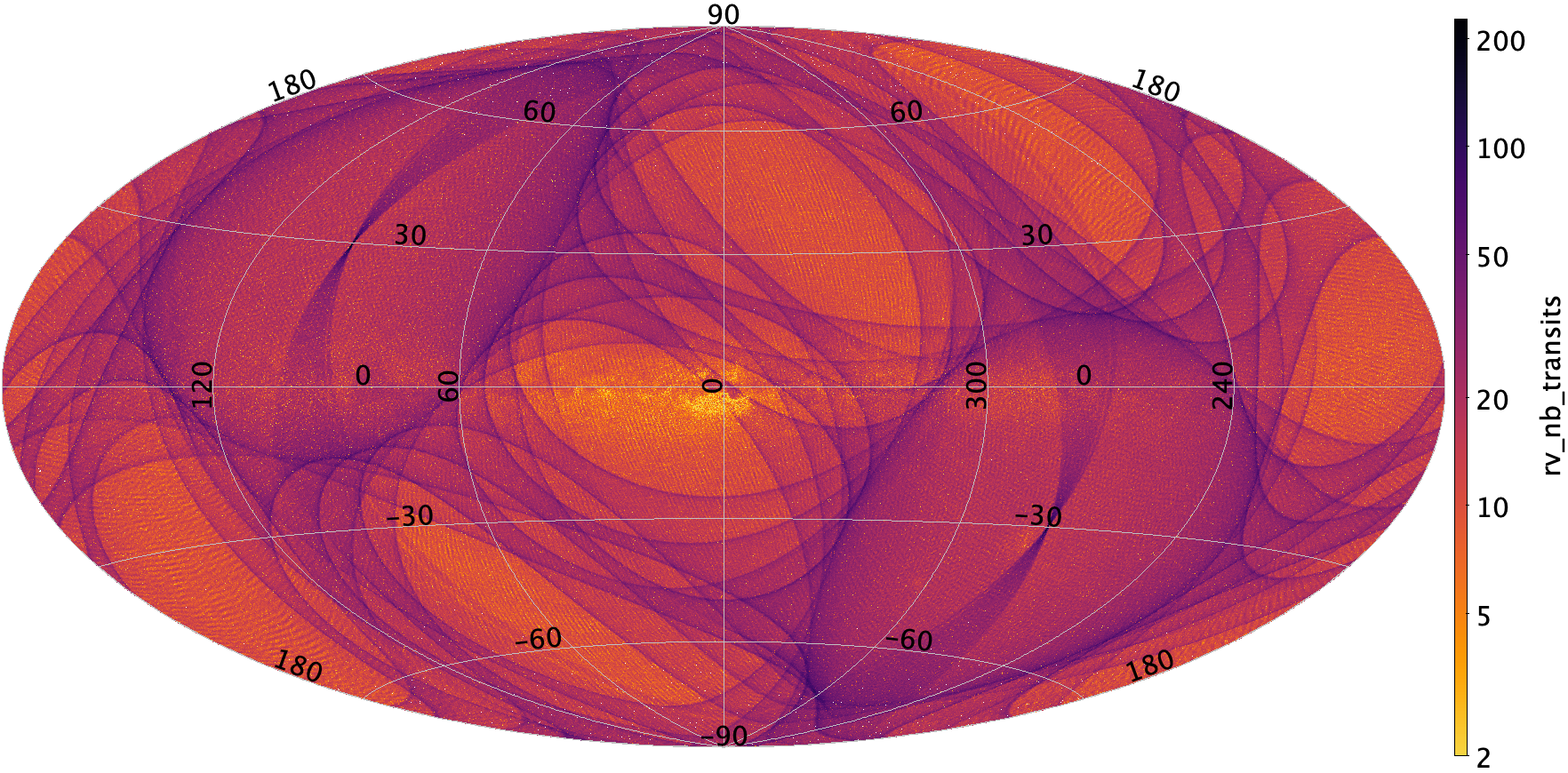}
\includegraphics[width=0.49\textwidth]{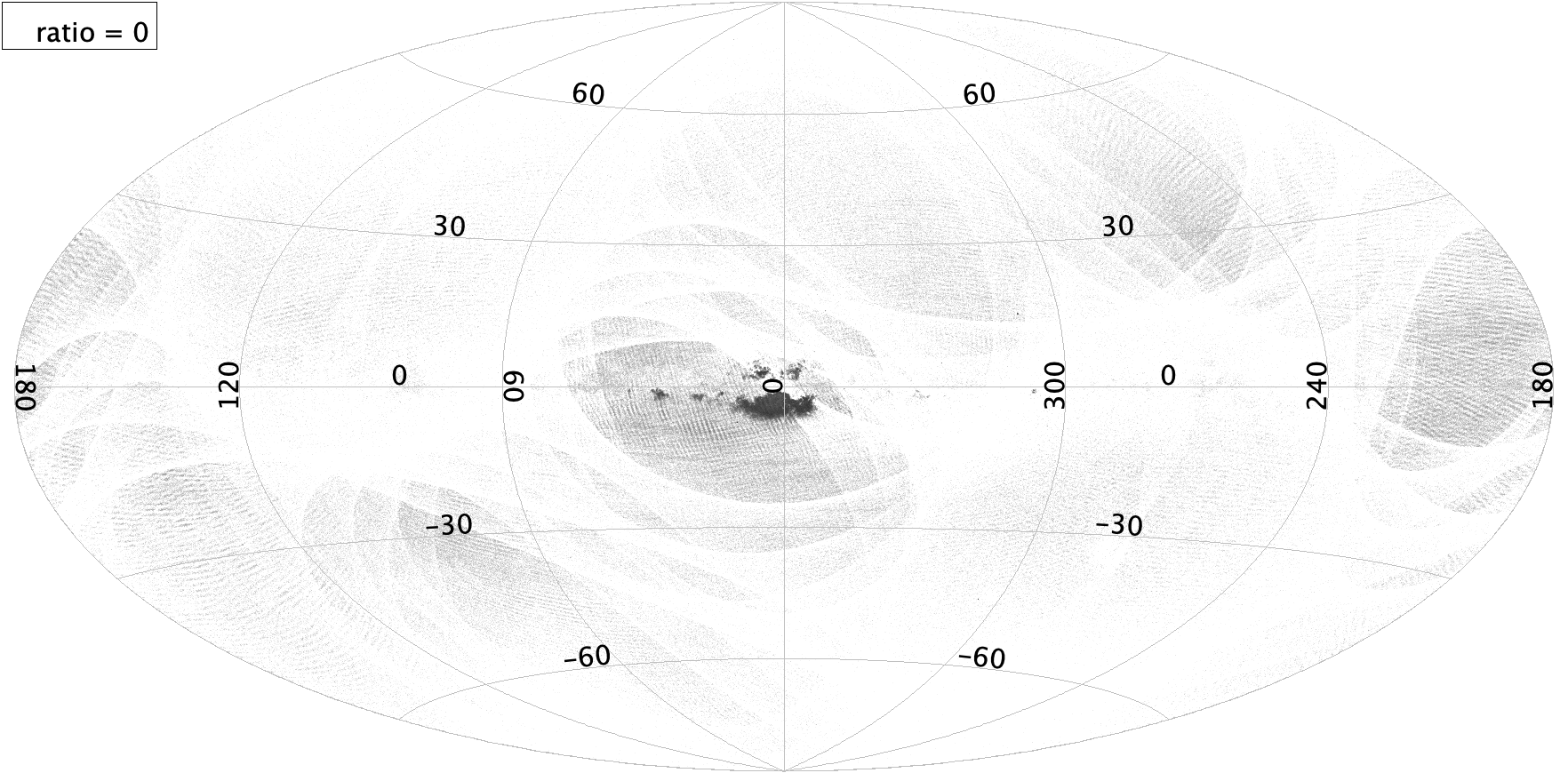}
    \caption{Hammer projections of sources where \texttt{radial\_velocity} is not null.  {\it Top left}: all sources colour-coded according to the ratio defined in Fig.~\ref{fig:histogram_deblended}.  {\it Bottom left}: all sources colour-coded according to \texttt{rv\_nb\_transits}.  {\it Top right}: sources with ratio $= 1$.  {\it Bottom right}: sources with ratio $= 0$.}
    \label{fig:hammer_projections}
\end{figure*}

Of the 33\,812\,183 sources in \Gaia\ DR3 with a published combined $\VR$, the distribution of deblended transits is shown in Fig.~\ref{fig:histogram_deblended}. Approximately 55\% of sources have fewer than one-third of their transits deblended, while roughly 1\% (452\,101 sources) have all of their transits deblended. As expected, the ratio of deblended transits approaches 1.0 in dense sky regions, such as the Galactic plane and the Magellanic Clouds (see Fig.~\ref{fig:hammer_projections}).

\subsubsection{Algorithm throughput and exclusion rates}\label{sec:throughput}
\begin{figure}[htbp]
    \centering
\includegraphics[width=1.0\columnwidth]{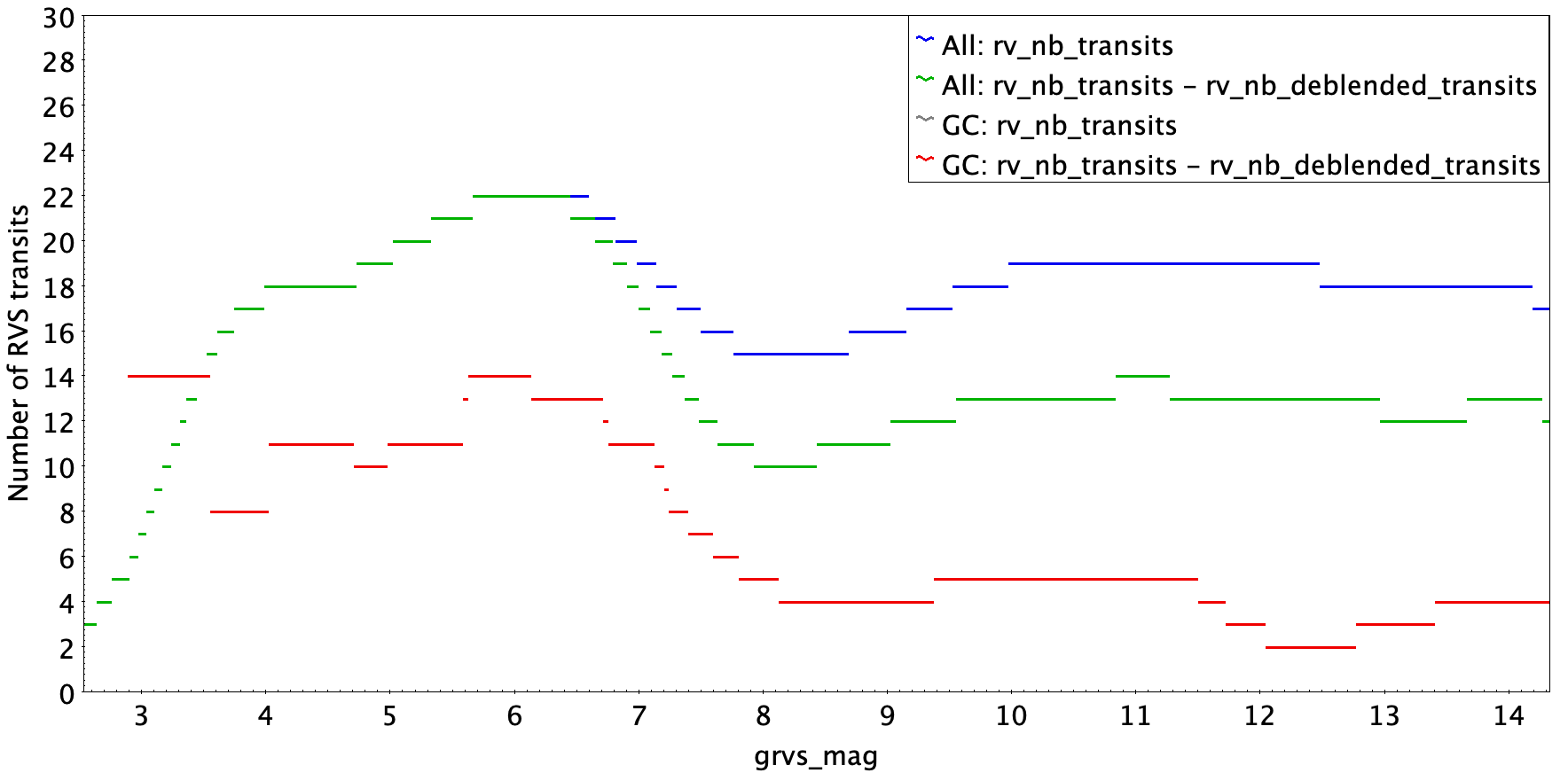}
    \caption{Number of RVS transits plotted as a smoothed running median as a function of \texttt{grvs\_mag}. ``All'' and ``GC'' refer to the entire \Gaia\ DR3 RVS sample and the Galactic centre sample respectively.  The GC rv\_nb\_transits is not visible because it is under the GC rv\_nb\_transits $-$ rv\_nb\_deblended\_transits line because rv\_nb\_deblended\_transits was selected to be zero in this sample.}
    \label{fig:running_median_transits}
\end{figure}

While the algorithm successfully recovers millions of spectra, some highly crowded regions, such as the Large Sagittarius Star Cloud, paradoxically show a high number of sources with zero successfully deblended transits (bottom-right panel of Fig.~\ref{fig:hammer_projections}). Analysis of these regions reveals that the throughput of the pipeline is largely limited by pipeline data exclusion rather than mathematical algorithm failure (see Fig.~\ref{fig:running_median_transits}). 

Transits are lost in these regions in three distinct ways, and only two of them are failures of the deblending algorithm.

The first is set by the onboard observing capacity. The RVS windowing scheme was sized against a maximum source density requirement of 36\,000 sources\,deg$^{-2}$, the number of samples read in the across-scan direction being limited to 72 accordingly \citep{cropper2018}. Where the source density is high enough, not every source can be assigned a window and many are therefore never observed at all; the sky regions in which this occurs are those in which the ratio of deblended to total transits falls to zero in Fig.~\ref{fig:hammer_projections}. A source without a window does not truncate the window of its neighbour, so such a pair is not a blend in the sense used here and there is no second window from which to build the mixing matrix. The light of the unwindowed source nevertheless falls on the detector and contaminates the spectrum of the source that was observed. These transits are flagged and, in \Gaia\ DR3, excluded from the processing, because the contamination is present but cannot be modelled and therefore cannot be removed. Counting only contaminants that fall within 3 magnitudes of the target, they account for approximately 41\% of the transits lost in the regions considered here.

The second and third mechanisms act on transits that were genuinely truncated onboard and do reach the deblending algorithm, and together account for a further 31\%. In the second, a window is allocated onboard, and therefore truncates its neighbour, but is not transmitted to the ground: the transit that is transmitted is truncated and does require deblending, but one or more of the windows needed to model it, and there may be several, is absent from the telemetry, so the cluster cannot be inverted. In the third, all the necessary windows are present and the failure is the numerical one described in Sect.~\ref{sec:filtering}. Of the 31\%, the great majority, 92\%, are lost in the second way and only the remaining 8\% in the third.

The three fractions are exclusive, so close to seven transits in ten are lost in these regions for want of data that were never acquired or never transmitted, and fewer than one in forty to a mathematical failure of the solver. The first mechanism is not a shortcoming of the deblending algorithm at all, since no blend in the present sense was ever formed; it is recorded here because it is the largest single cause of transit loss in crowded fields and because the algorithm cannot recover the affected spectra.

The balance is different for the mission as a whole. Across the broader \Gaia\ DR3 dataset approximately 600 million blended windows (53\%) fail deblending, and these are dominated by the opposite cause: the AC peaks of the two overlapping spectra lie too close together for a stable matrix inversion. The distinction matters for what can be recovered. Relaxing the RCN threshold acts only on this second population, since it admits marginally conditioned samples that would otherwise be masked; it cannot recover a blend whose secondary window was never transmitted. Gains from a lower threshold are therefore to be expected across the sky at large, but not in the most crowded regions, where the limitation is the completeness of the telemetry rather than the conditioning of the matrix.

\subsection{Applicability to future releases}\label{sec:future}

The deblending algorithm described above is a property of the spectroscopic
pipeline, not of any one data release, and it is applied unchanged in \Gaia\ DR4. It
is nevertheless worth separating explicitly which of the results reported here
follow from the mathematics of the method and which depend on the particular
dataset to which it was applied.

The following are invariant, and can be assumed to hold for any release
processed with this pipeline. The forward model of the blended signal and its
inversion by SVD are unchanged. So too are the two scalings
that govern the output noise, namely the increase of the deblended flux
standard deviation by approximately $\sqrt{2}$ for a well-conditioned blend and
the $1/w_{j}^{2}$ dependence of the deblended variance, which together imply
that performance will always degrade as the AC peaks of two overlapping spectra
approach each other. The dominant failure mode, an ill-conditioned inversion
for closely separated AC peaks, is likewise intrinsic. Finally, the
qualitative validation result should persist: because the method introduces no
systematic velocity offsets, but does amplify cross-talk noise, deblending will
continue to degrade epoch $\VR$ precision while improving combined $\VR$
precision, provided the recovered epochs remain a substantial fraction of a
source's transits.

The following are release-dependent and should be re-derived rather than
carried over. The filtering thresholds of Sect.~\ref{sec:filtering} are configurable pipeline
parameters rather than properties of the method. The value adopted for the
reciprocal condition number, $\mathrm{RCN} < 0.5$, was used for both \Gaia\ DR3 and
\Gaia\ DR4, but it encodes a trade-off that may be set differently in future
releases: a lower threshold admits more marginally conditioned samples and
therefore recovers additional spectra, at the cost of a larger contribution of
amplified cross-talk noise to the recovered fluxes. Lowering it is under
investigation for \Gaia\ DR5, but the resulting gain in recovered spectra and,
crucially, the effect on the accuracy and precision of the derived radial
velocities have not yet been quantified; the threshold should not be regarded
as fixed, and any reprocessing should re-establish it against the science
requirements of the release in question. The same applies to the limit of 300
flagged samples above which a spectrum is discarded entirely. The AC LSF and
AC peak positions are supplied by the calibration
pipeline, so any improvement in that calibration propagates directly into the
accuracy of the mixing matrix $M$ and hence into the quality of the deblended
fluxes. Background subtraction is similarly external: the variation of precision
with heliotropic spin phase and along the mission
(Figs.~\ref{fig:precision_vs_spin} and \ref{fig:precision_vs_obmt})
arises from underestimated background levels in the straylight map, and will
change with any revision of that map. The ratio of the deblended to the unblended precision is close to constant with spin phase, so this variation affects both samples in the same proportion; the isolated excursions of that ratio with OBMT remain unexplained. The fraction of a source's transits that are
deblended is set by the local source density and by the range of scan angles at
which the source is observed, rather than by the duration of the mission:
additional transits add to the blended and the unblended counts alike. It has
accordingly proved stable between releases, averaging 22\,\% in \Gaia\ DR3 and
about 24\,\% in \Gaia\ DR4 at $G_{\mathrm{RVS}}^{\mathrm{ext}} \le 14$\,mag
\citep{DR4-DPACP-241}, despite the substantially larger number of transits per
source in the latter. Since the gain in combined $\VR$ precision scales with
this fraction, the size of the improvement should be comparable in future
releases unless the filtering parameters of Sect.~\ref{sec:filtering} are
changed.

Two further points follow. First, the analysis of
Sect.~\ref{sec:throughput} shows that the limitation on throughput is not the
same everywhere. Across the sky at large it is the conditioning of the
inversion, which is the population on which a relaxed RCN threshold acts
directly. In the most crowded regions the dominant limitation is instead the
completeness of the telemetry, since the majority of the failures there follow
from a secondary window that was never transmitted. Those transits cannot be
recovered by any reprocessing, the data having never reached the ground; the
limitation would have had to be addressed in the onboard window allocation and
deletion policy, and it therefore sets a ceiling on what deblending can
contribute in the densest fields. A relaxed threshold would nonetheless also recover part of the
remaining failures there, those that arise from an unstable inversion rather
than from absent data, so the two act together rather than exclusively. The
8\% quoted above should not be read as the frequency with which the inversion
fails: it is a proportion of all the transits lost in those regions, and the
great majority of those never reach the algorithm at all. Among the blends that
do arrive with all their windows, the proportion whose inversion is unstable may
well be higher in crowded fields than elsewhere, since the same crowding makes
it more likely that the AC peaks of two overlapping spectra lie close together.
Whether that is so is a question for the threshold tests rather than one the
present data settle. A separate and purely algorithmic limitation is
the exclusion of 2D windows noted in Sect.~\ref{sec:algorithm}: the spectra of
the brightest sources are not deblended at all, although the information needed
to do so is present in the telemetry. Extending the treatment to 2D windows
would recover them. \Gaia\ DR4 does not do so either, but it flags the transits
concerned, those whose 2D window overlaps another 2D window or a bright 1D
window, so that the affected spectra can at least be identified
\citep{DR4-DPACP-241}.
Second, the granularity at which deblending is recorded in the archive has
changed between releases. \Gaia\ DR3 publishes per-source counts, namely
\texttt{rv\_nb\_deblended\_transits} in \texttt{gaia\_source} and
\texttt{deblended\_ccds} in \texttt{rvs\_mean\_spectrum}, which allow sources to
be selected or weighted according to how much of their data was deblended, and
which are what make the present analysis possible. They do not, however,
identify which individual transit of a given source was deblended. \Gaia\ DR4
publishes per-transit flags \citep{DR4-DPACP-241}, so that individual deblended
epochs can be selected or excluded directly; the properties of the \Gaia\ DR4
epoch radial velocities are described by \citet{Blomme2026}. We recommend that
users exploiting either level of information pay particular attention to
crowded fields, where the deblended fraction of a source's transits approaches
unity and the noise amplification is correspondingly most severe.

\section{Conclusions}

The \Gaia\ spectroscopic pipeline deblends overlapping RVS CCD spectra, a capability introduced for \Gaia\ DR3 and applied unchanged in \Gaia\ DR4. It marks a critical upgrade from \Gaia\ DR2, which excluded overlaps altogether. This paper details the mathematical formulation of this algorithm and validates its impact on the resulting epoch and combined radial velocities, as well as on the final published mean RVS spectra. Section~\ref{sec:future} sets out which of the results reported here are properties of the method, and should therefore be expected to hold for any release processed with this pipeline, and which characterise the \Gaia\ DR3 dataset specifically and should be re-derived for later releases.

Validation against ground-based data confirms that the deblending algorithm preserves radial velocity accuracy without introducing systematic offsets. While the matrix inversion required to separate overlapping spectra inherently amplifies cross-talk noise --- thereby degrading the precision of individual epoch spectra --- the recovery of these otherwise lost transits significantly improves the precision of the final combined radial velocities. 

This pipeline upgrade had a profound impact on the volume and quality of the \Gaia\ DR3 catalogue. The deblending algorithm enabled the publication of an additional 503\,345 combined radial velocities (1.5\% of the total) that would have otherwise been discarded. 

\Gaia\ DR3 marks the first publication of these mean RVS spectra, releasing a high-quality subset of 999\,645 sources; their processing and the composition of the released subset are described in Appendix~\ref{sec:spectra}.

Despite these specific edge cases, the successful implementation of the deblending algorithm has been instrumental to the scientific output of \Gaia\ DR3. This is apparent across the papers published alongside the release: the inclusion of deblended spectra extended the combined radial velocity sky completeness to reach the Galactic bar for the first time \citep{Katz2023,Drimmel2023}. It dramatically increased the number of available epoch radial velocities for multiplicity \citep{Arenou2023} and variability studies \citep{eyer2023}. Finally, the resulting high-S/N mean spectra were fundamental in creating high-fidelity golden samples \citep{Creeveypvp2023}, mapping the spatial structure of the Galactic interstellar medium via the 862-nm Diffuse Interstellar Band \citep{Schultheis2023}, and delivering the largest all-sky compilation of stellar chemo-physical parameters ever published \citep{reciopvp2023}. The same algorithm underpins the RVS data products of \Gaia\ DR4 \citep{DR4-DPACP-241}, for which the per-transit deblending flags are published, allowing users to identify deblended measurements directly. The properties of the \Gaia\ DR4 epoch radial velocities, which include deblended transits, are described by \citet{Blomme2026}.

\section*{Acknowledgements}
\addcontentsline{toc}{chapter}{Acknowledgements}
This work presents results from the European Space Agency (ESA) space mission \textit{Gaia}. \textit{Gaia} data are being processed by the \textit{Gaia} Data Processing and Analysis Consortium (DPAC). Funding for the DPAC is provided by national institutions, in particular the institutions participating in the \textit{Gaia} MultiLateral Agreement (MLA). The \textit{Gaia} mission website is \url{https://www.cosmos.esa.int/gaia}. The \textit{Gaia} archive website is \url{https://archives.esac.esa.int/gaia}.

\bibliographystyle{aa} 
 \bibliography{seabroke}

\begin{appendix}
\nolinenumbers

\section{The \Gaia\ DR3 mean RVS spectra}\label{sec:spectra}

\subsection{Processing the combined spectra}
The mean source spectra are obtained by combining the cleaned, calibrated, and initially normalised CCD spectra onto a common wavelength grid. The spectra are first cut to 846--870\,nm to avoid the RVS filter wings, and the pre-launch nominal filter response is divided out.

Spectra with $T_{\mathrm{eff}} > 3500$\,K are continuum-normalised using a second-degree polynomial fit with iterative sigma-clipping. Conversely, late-M stars ($T_{\mathrm{eff}} < 3500$\,K) exhibit steep slopes due to TiO molecular bands, making pseudocontinuum fitting unreliable. These spectra, along with noisy spectra ($\mathrm{S/N} < 5$), are instead normalised by dividing by a constant (the 50th percentile of the fluxes).

Prior to averaging, the spectra are Doppler-shifted to the rest frame. For targets with $G_{\mathrm{RVS}} \le 12$\,mag, the individual CCD spectra are shifted using their precise epoch $\VR$. For targets with $G_{\mathrm{RVS}} > 12$\,mag, the combined $\VR$ is utilised instead. The spectra are then linearly interpolated onto a uniform 0.01\,nm grid. At each wavelength sample, the final flux is computed as the mean of the constituent spectra fluxes. The associated uncertainty is calculated as the standard uncertainty on the mean ($\sigma/\sqrt{N}$, where $\sigma$ is the standard deviation of the contributing fluxes and $N$ is the number of contributing spectra samples). Notably, this final flux uncertainty is derived empirically purely from the scatter of the individual epoch fluxes at that sample; it is not computed via a formal mathematical propagation of the single-spectrum flux uncertainties. Consequently, the inflated uncertainties originating from the deblending matrix inversion are not directly propagated into the final published standard uncertainty.

\subsection{Selection of the released subset}

\begin{figure}[htbp]
    \centering
  \includegraphics[width=1.0\columnwidth]{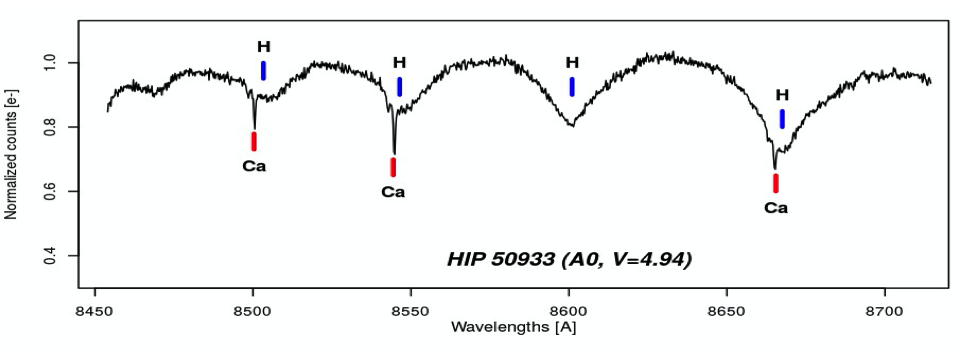}
\includegraphics[width=1.0\columnwidth]{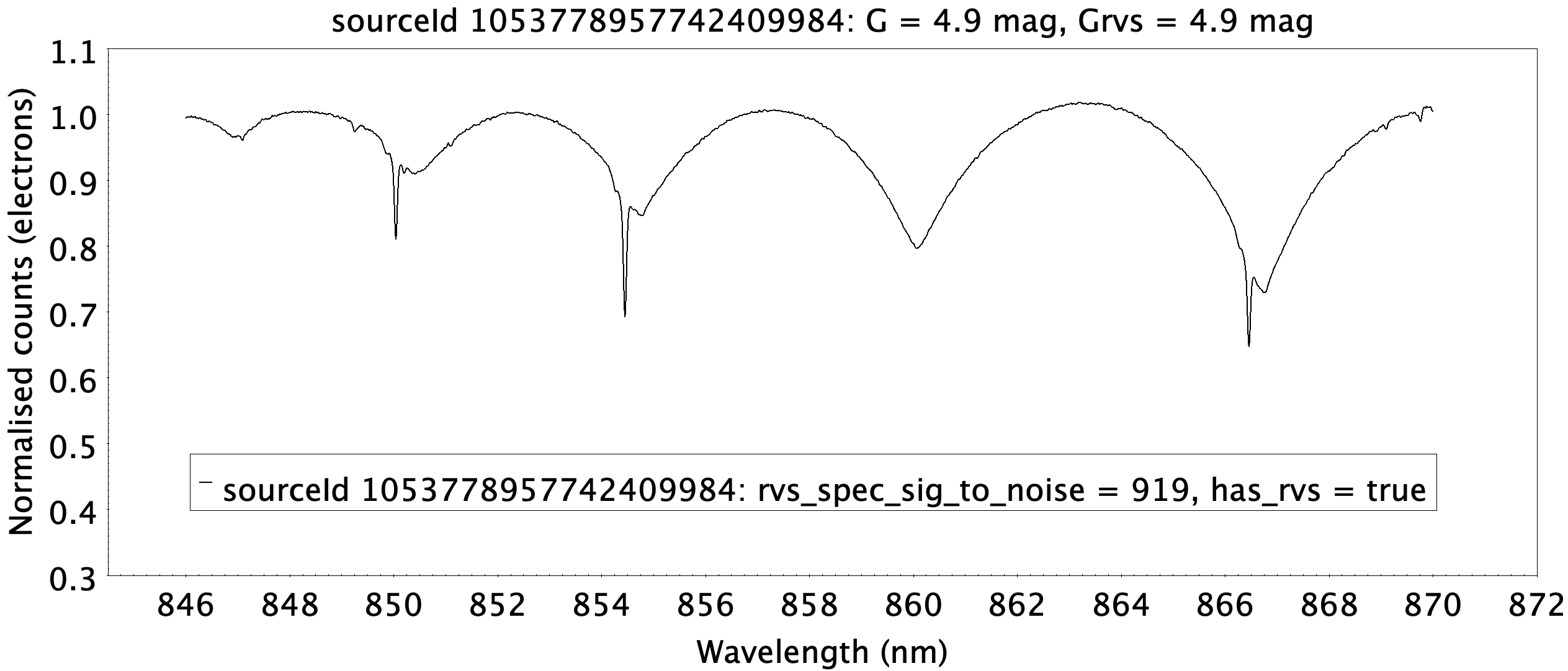}
    \caption{\textit{Gaia} Picture of the Week (\url{https://www.cosmos.esa.int/web/gaia/iow_20141124}) transit spectrum from 2014 (top) and the corresponding \Gaia\ DR3 mean RVS spectrum (bottom).}
    \label{fig:snr_improvement}
\end{figure}

For \Gaia\ DR3, the astrophysical parameter pipeline processed a dataset that included deblended spectra, as it was found to yield a higher signal-to-noise ratio (S/N)  and superior parameter estimations. The improvement in S/N achieved by transitioning from a single transit spectrum to a combined mean spectrum is illustrated in Fig.~\ref{fig:snr_improvement}. 

For \Gaia\ DR3 we aimed for the release of a limited set of mean RVS spectra initially belonging to 1 million targets. The selection was made
just after the final processing of the CU8 Astrophysical parameter inference system (Apsis) pipeline \citep{Creevey2023} and before the end of the result validation, including those from the General Stellar Parametrizer-Photometry (GSP-Phot, \citealt{Andrae2023}) and General Stellar Parametrizer-Spectroscopy (GSP-Spec, \citealt{Recio2023}). Therefore, the various criteria were applied on its results (e.g. $T^\mathrm{GSP-Phot}_\mathrm{eff}$) before post-processing. The selection consists of four distinct samples built as follows:

\begin{enumerate}
\item 650\,000 spectra were selected based on the ongoing validation of the GSP-Spec astrophysical parameters. Stars of that sample have a $T^\mathrm{GSP-Spec}_\mathrm{eff}$ ranging from 3\,500~K to 10\,000~K, and APs of sufficient quality.
\item 250\,000 spectra with SNR(RVS) homogeneously distributed over 15 to 25, and from targets with $T^\mathrm{GSP-Phot}_\mathrm{eff}$ ranging from 3\,500~K to 10\,000~K.
\item 50\,000 stars with 3\,100~K $\le T^\mathrm{GSP-Phot}_\mathrm{eff} \le$ 3\,500~K (i.e. lower boundary fixed by CU6's post-processing).
\item 50\,000 stars with 10\,000~K $< T^\mathrm{GSP-Phot}_\mathrm{eff} \le$ 14\,500~K (i.e. upper boundary fixed by CU6's post-processing).
\end{enumerate}

\begin{figure*}
    \centering
\includegraphics[width=1.0\textwidth]{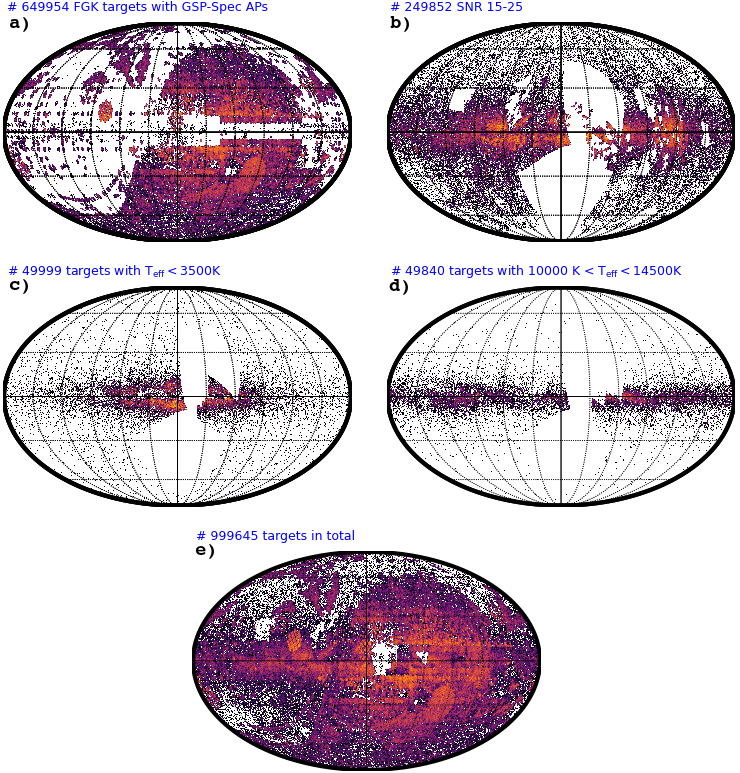}
    \caption{Sky density map of the sources with a \Gaia\ DR3 published mean RVS spectrum. The adopted healpix map level is 64. The number of targets included per map, as well as a short description of the sample, are written in blue.}
    \label{fig:sky_density_map}
\end{figure*}

\begin{figure}[htbp]
    \centering
\includegraphics[width=1.0\columnwidth]{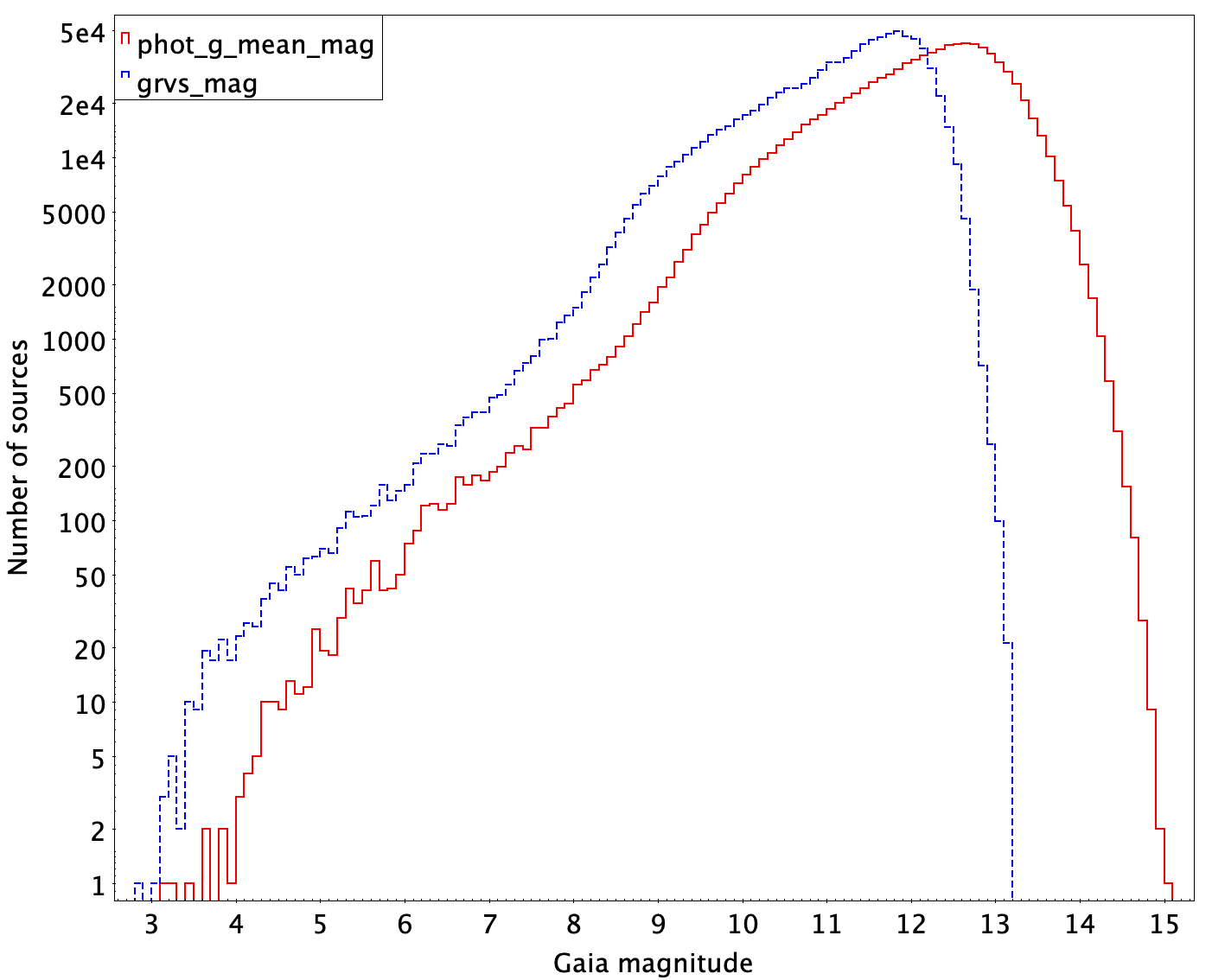}
    \caption{\texttt{phot\_g\_mean\_mag} and \texttt{grvs\_mag} of sources with mean RVS spectra (\texttt{has\_rvs}).}
    \label{fig:gmag_vs_grvs}
\end{figure}

\begin{figure*}
    \centering
 \includegraphics[width=1.0\textwidth]{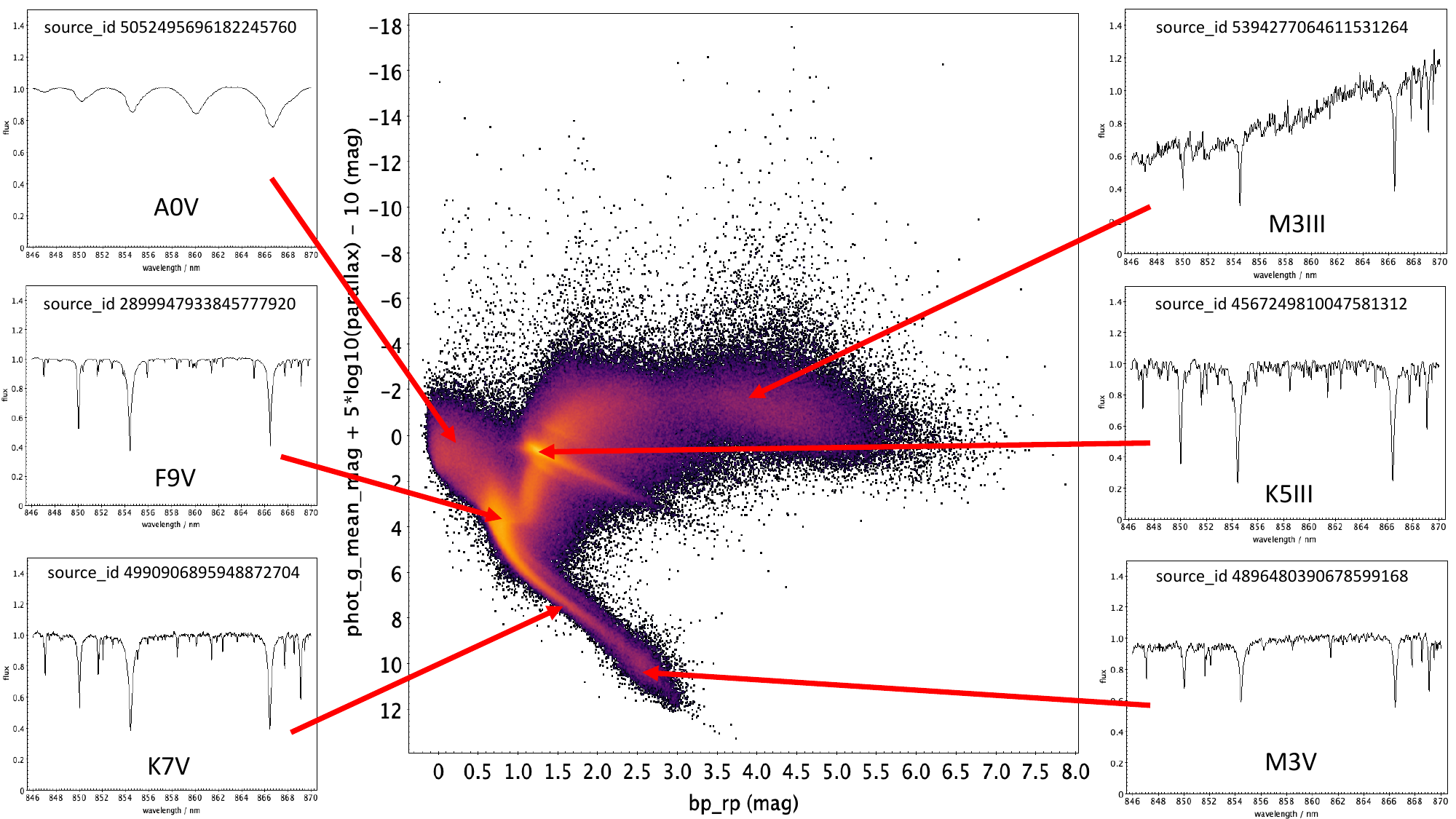}
    \caption{H-R diagram illustrating mean RVS spectra of different stellar types.}
    \label{fig:hr_diagram_spectra}
\end{figure*}

Because in the first phases of the validation CU8 uses published lists of astrophysical parameters to assess the quality of its results, the spatial distribution of the first sample (panel a of Fig.\,\ref{fig:sky_density_map}) shows patterns that match the footprints of various catalogues and surveys.
The parallel structures at $|b| > 10^{\circ}$ follow the footprint of the RAdial Velocity Experiment sixth data release (RAVE DR6, \citealt{steinmetz2020}).  Comparison of Fig.\,\ref{fig:sky_density_map} with \citet{marchiori2019} fig. 7 reveals that the grid at $(l,b)\approx(80,15)^{\circ}$ is the footprint of {\it Kepler} \citep{Borucki2010}, the grids following the celestial equator is the footprint of {\it Kepler}-K2, and the overdensity at $(l,b)\approx(270,-30)^{\circ}$ is the footprint of the Transiting Exoplanet Survey Satellite (TESS, \citealt{Ricker2015}) Continuous Viewing Zones.  This selection dictates how the sample manifests in terms of apparent magnitude (Fig.~\ref{fig:gmag_vs_grvs}). Examples of the resulting mean RVS spectra for a variety of stellar types are shown in Fig.~\ref{fig:hr_diagram_spectra}.

The targets of the remaining three samples are also showing gaps in their sky distribution (panels b, c, and d of Fig.\,\ref{fig:sky_density_map}).  After satisfying the S/N or $T_\mathrm{eff}$ requirement (before final validation), the targets were extracted directly from lists sorted on source IDs. As a consequence, and as shown in Fig.\,\ref{fig:sky_density_map} (Panel e), the complete target list with RVS spectra published in \Gaia\ DR3 is non-homogeneously distributed over the sky.

\begin{figure}[htbp]
    \centering
 \includegraphics[width=1.0\columnwidth]{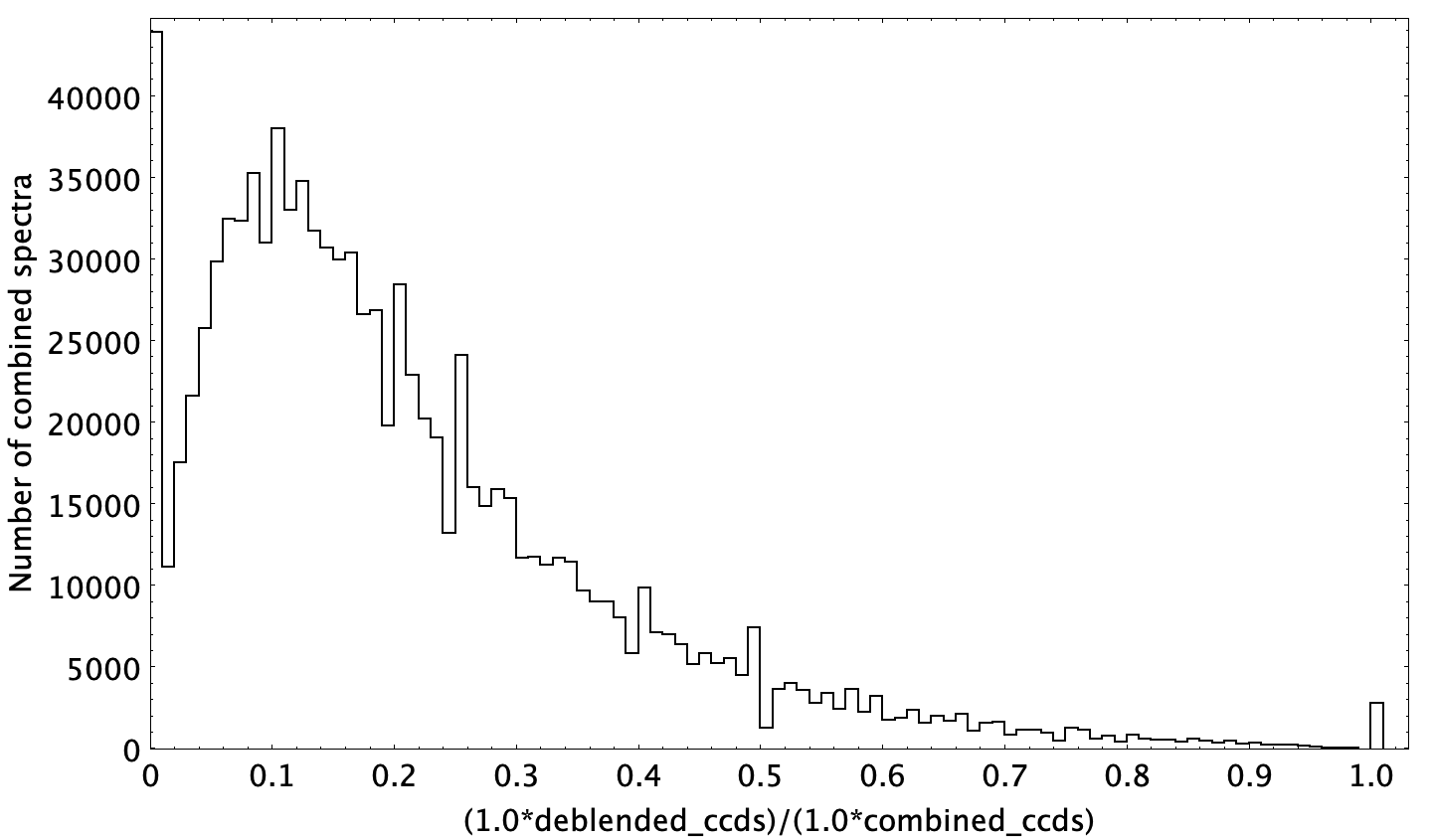}
    \caption{Histogram of the ratio of the number of deblended CCD spectra per source (\texttt{deblended\_ccds}) and the total number of CCD spectra (\texttt{combined\_ccds}), where \texttt{deblended\_ccds} and \texttt{combined\_ccds} are fields in the RAW data structure of combined spectra, accessed via Datalink.}
    \label{fig:deblended_ratio_spectra}
\end{figure}

\begin{figure*}
    \centering
  \includegraphics[width=1.0\textwidth]{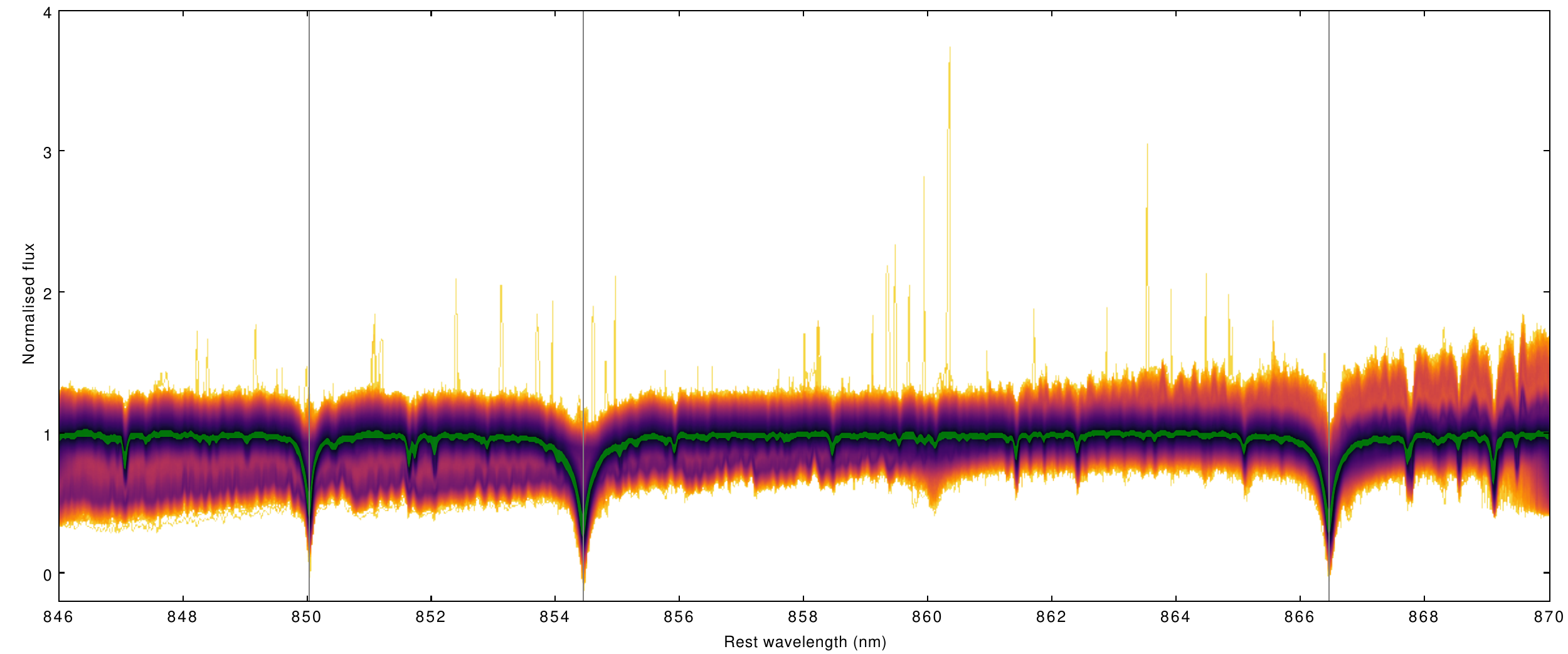}
    \caption{Normalised flux as a function of rest wavelength of all 999\,645 mean RVS spectra in \Gaia\ DR3. The green line is the median spectrum and the vertical lines delineate the rest wavelengths of the three calcium lines.}
    \label{fig:all_spectra_plot}
\end{figure*}

Of the published combined spectra, 96\% incorporate at least one deblended CCD spectrum, and 2\,775 spectra are composed entirely of deblended CCDs (see the distribution of contributing deblended spectra in Fig.~\ref{fig:deblended_ratio_spectra}). Figure~\ref{fig:all_spectra_plot} confirms that the vast majority of these 999\,645 mean spectra have been successfully normalised and correctly shifted to the rest frame, although a small fraction of spectra containing uncorrected cosmic rays or emission lines survived post-processing.

\end{appendix}

\end{document}